\documentclass[twocolumn,prx,aps,floatfix,superscriptaddress,longbibliography]{revtex4-1}
\usepackage{lipsum} 
\usepackage[latin9]{inputenc}
\usepackage{amsmath}	
\usepackage{amssymb}
\usepackage{bm}
\usepackage{graphicx}
\usepackage{esint}
\usepackage{times}
\usepackage{siunitx}
\usepackage{epsfig}
\usepackage{epstopdf}
\usepackage[table]{xcolor}
\usepackage{booktabs}
\usepackage{multirow}
\usepackage{float}
\usepackage{appendix}
\usepackage{hyperref}

\newcommand{\ZZU}{Quantum Information Institute, School of Physics and Laboratory of Zhongyuan Light, Zhengzhou University, Zhengzhou 450001, China}
\newcommand{\WIPM}{State Key Laboratory of Magnetic Resonance and Atomic and Molecular Physics, Wuhan Institute of Physics and Mathematics, Innovation Academy of Precision Measurement Science and Technology, Chinese Academy of Sciences, Wuhan 430071, China}

\begin{document}
	
\title{Observation of Stochastic Thermodynamics under a Finite-Size Reservoir}
\author{Xi Wang}
\altaffiliation{Co-first authors have the same contributions}
\affiliation{\ZZU}

\author{K.-F Cui}
\altaffiliation{Co-first authors have the same contributions}
\affiliation{\ZZU}

\author{J.-F. Wei}
\affiliation{\ZZU} 
\author{Z. Wang}
\affiliation{\ZZU} 

\author{J.-T. Bu}
\affiliation{\ZZU}

\author{M. Feng}
\affiliation{\WIPM}

\author{L.-L. Yan}
\email{llyan@zzu.edu.cn}
\affiliation{\ZZU}

\author{Gang Chen}
\email{chengang971@163.com}
\affiliation{\ZZU}
	
\begin{abstract}
A nanoscale system generally has a limited heat reservoir resource, where the heat exchange between system and reservoir will induce fluctuation of reservoir's temperature and energy. However, the difficulties of real-time dissipative control and stochastic trajectory measurement make the experimental supports extremely lacking in the small system. Here we experimentally realize the finite-size stochastic thermodynamic process by carefully developing a stochastic jump trajectory feedback measurement method in the trapped $^{40}$Ca$^+$ ion platform. We have observed the stochastic thermodynamic trajectories of population jump, reservoir's energy and transient temperature, and further confirm the second law of thermodynamics in the finite-size small system by ensemble averaging on the stochastic trajectories of thermodynamic quantities. Besides, by elaborately designing a finite-size Szil{\'a}rd engine, we experimentally assess the information-to-work conversion in the finite-size regime, where the fluctuation of energy and temperature imposes restrictions on the conversion efficiency, and an optimal temperature is observed for the given initial heat reservoir energy. These results provide a new experimental support for the optimal design of nanoscale quantum heat engine and information-to-work processing.
\end{abstract}
	
\maketitle
	
Stochastic thermodynamics, breaking the limitations of large-scale traditional thermodynamic theory, has been widely applied to study the nonequilibrium dynamics~\cite{Seifert2005,Leggio2013,Seifert2012,Harris2007,Strasberg2022,Esposito2009,VanDenBroeck2015,Crooks1999,Schmiedl2007,Rao2016,Rao2018} and understand the new roles of energy, information and entropy production~\cite{SagawaUeda2010,Parrondo2015,Barker2022,Gour2015,yan2024,Toyabe2010,Gallavotti2020,Melo2025,yan2018} in the small-scale systems. Unlike the large-scale system, a small-scale system is always accompanied by a finite-size heat reservoir~\cite{Schnell2012,Ajisaka2013,Schaller2014,ReebWolf2014,Amato2020,RieraCampeny2021,Lobejko2021,Strasberg2021,deLosSantos2013},   where the finiteness creates some new interesting restricted thermodynamic effects. For instance, when a stochastic energy exchange occurs, the finite heat capacity and energy of reservoir will induce the large fluctuations of both temperature and entropy~\cite{vanDenBerg2015,Suomela2016,Davis2022,FeiMa2024}, which can significantly affect the thermodynamic performance of small system, such as the work output and efficiency of heat engines~\cite{Ondrechen1981,Izumida2014,Wang2014,Ma2020,Knight2024,Mamede2026,Bera2021,PozasKerstjens2018,ContrerasVergara2023,Xiao2023}. However, subjected to small scale, these effects can only be observed in the sufficiently "quantized" nanoscale system. 

In order to better understand and observe the featured finite-size effects, more endeavours have been proposed to reveal their essence properties based on some actual physical systems~\cite{Simon2006,Johannes2016,Moreira2023,Matern2024,So2026,GallegoMarcos2014}, and provide the new frameworks and tools to study the non-equilibrium thermodynamic effects at the microscopic level~\cite{Quan2007,Koski2014,Champain2024,Karimi2020}. Besides, limited by the finite heat source, the system cannot continuously provide or absorb heat, making the optimization problem of energy conversion become particularly important~\cite{Johal2016,Tajima2017,Richens2018,Mohammady2019,Yuan2022}. However, limited by the real-time dissipative control and feedback measurement of stochastic trajectory, the experimental supports of  trajectory-based finite-size stochastic thermodynamics are extremely lacking, restricting the advances of finite-size non-equilibrium thermodynamics.

Here we address this gap by experimentally demonstrating a finite-size stochastic thermodynamic (FSST) process in the trapped ion system equipped by a finite-size heat reservoir. To observe the effect of information feedback in the finite-size dynamics, we measure the stochastic quantum jump evolution trajectory of the population, energy and temperature under the real-time state-dependent feedback control, instead of by the evolution of master equation. We then directly obtain the ensemble average of thermodynamic quantities by averaging on the evolution trajectories, where the stochastic entropy temperature and energy jumps exhibit the finite-size fluctuation effects of reservoir. Finally, we demonstrate the information-to-work dynamics of a finite-size Szil{\'a}rd heat engine model, where the finite-size heat reservoir limits the conversion efficiency always not exceeding the limit of infinite-size, and an optimal temperature is observed to obtain the maximal conversion efficiency.
    
\begin{figure}[htpb]
\centering
\includegraphics[width=0.98\linewidth, height=0.72\linewidth]{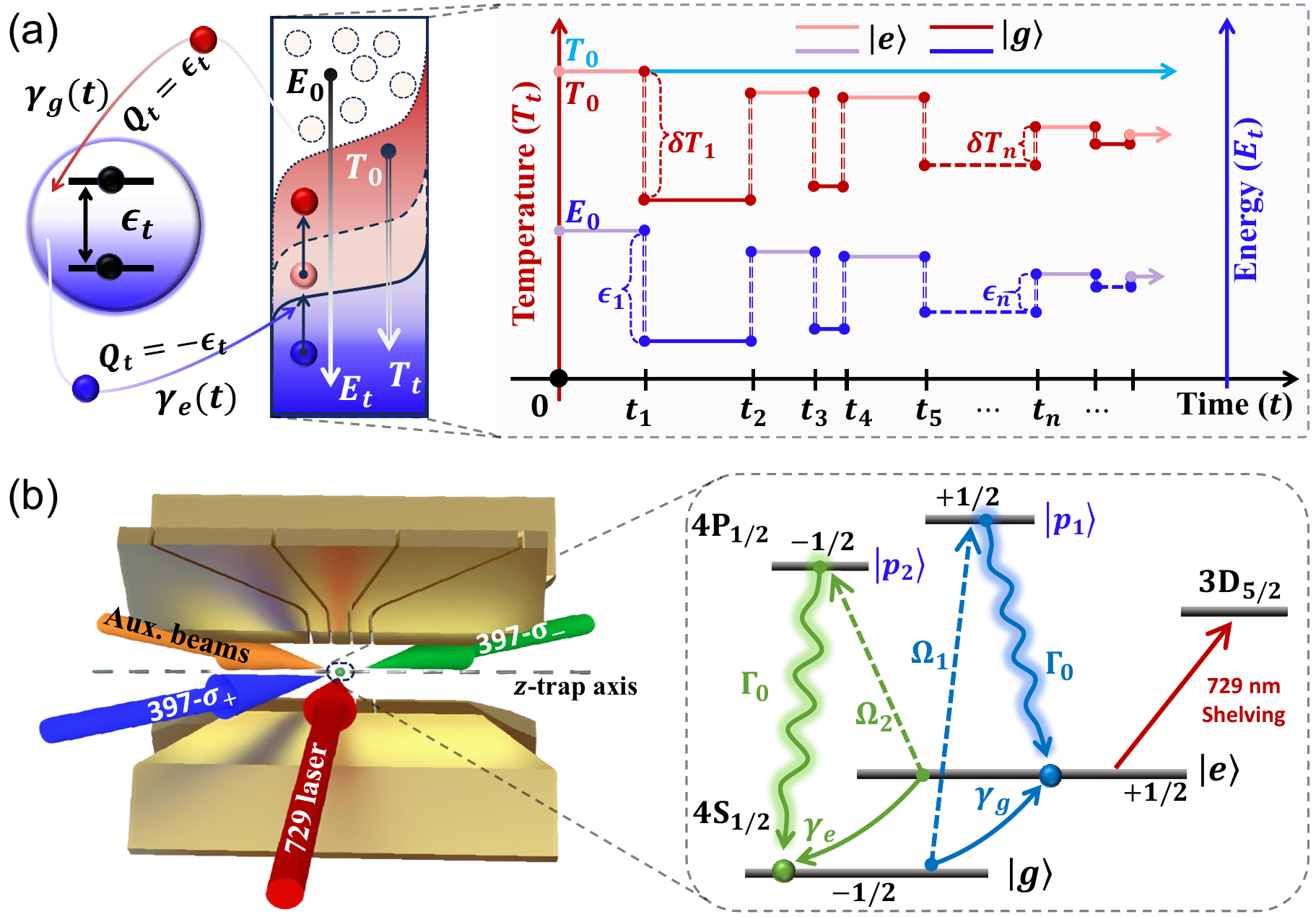}
\caption{(a) Scheme of a two-level system coupled to a finite-size reservoir, where the temperature (red line) and energy (blue line) shows the time-dependent stochastic fluctuation as the energy exchange at different times while the temperature of infinite reservoir (green line) always keeps unchanged.  (b) Sketch of ion trap with two segmented gold covered rf blades and two dc blades with a five-segment structure for the ion position control. Inset: The scheme of energy levels to construct an effective two-level system equipped with a well controllable dual-dissipation channel.}
 \label{Fig:1}
 \end{figure}

\textit{Finite-size stochastic thermodynamics\text{---}}We consider the dynamic process of energy exchange between a two-level system and a finite-size heat reservoir~\cite{SM}, as shown in Fig.~\ref{Fig:1}(a), where an energy quantum, transferred between the system and heat reservoir, exchanges a quantized stochastic energy $\epsilon_t$ at the time $t$. The dynamics of system can be described by the phenomenological stochastic master equation (SME) as $\dot{\bm{r}}(t)=\bm{M}\bm{r}(t)$, where the stochastic trajectory is given as $\bm{r}(t)  = [r_{g}(E_t), r_{e}(E_t-\epsilon_t)]$ and transition matrix of two-level system along this trajectory is corresponding to $\bm{M}=\left[ -\gamma_g(\epsilon_t, E_t) , \ \gamma_e(\epsilon_t, E_t - \epsilon_t); \  \gamma_g(\epsilon_t, E_t), \  -\gamma_e(\epsilon_t, E_t - \epsilon_t) \right]$. In the transient quasi-equilibrium state, the time-dependent dissipative rates induced by the heat reservoir are given as $\gamma_g(\epsilon_t, E_t) = \gamma_0 f(\epsilon_t, E_t)$ and $\gamma_e(\epsilon_t, E_t) = \gamma_0 [1 - f(\epsilon_t, E_t)]$ for the states $|g\rangle$ and $|e\rangle$, respectively, where $\gamma_{0}$ denotes the initial total dissipative rate and $f(\epsilon_t, E_t)$ is the reservoir-dependent distribution. 

Due to the stochastic fluctuation of energy at different times, the values of dissipative rates and distribution are also stochastic, and thus need to be real-time controlled by the feedback measurement. In our experiment, we assume the thermalization process to be instantaneous, i.e., without considering the relaxation time to reach the quasi-equilibrium state with heat reservoir, thus making the dissipative rates obey the Fermi distribution $f(\epsilon_t,E_t)=1/[1+\exp{(\epsilon_t/T_t)}]$ (the Boltzmann constant $k_b=1$) with the transient temperature defined as $T_t=\sqrt{2E_t/C}$ and $C$ denoting the states density. 

By ensemble averaging on the stochastic trajectories, the evolution of probability distribution can be obtained as $\bm{p}(t)=[p_{g}(t), p_{e}(t)]$ with $p_{g}(t)=\mathsf{E}[r_g(E_t)]$ and $p_{e}(t)=\mathsf{E}[r_e(E_t-\epsilon_t)]$ with $\mathsf{E}$ denoting ensemble average over the stochastic trajectories. Alternative, the average dynamics can also be described in the form of Lindblad master equation (LME) based on the ensemble average reservoir energy (see supplementary materials~\cite{SM} and End Matter). Compared with the SME, though this dynamics can provide a more direct quantum dynamical description and decrease the complexity of numerical calculation and experimental measurement, the fluctuation effect is averaged out and some featured thermodynamical effects cannot be demonstrated. To observe the finite-size effect, we thus implement our experiments according to the SME.
 
\textit{Experimental system\text{---}}As shown in Fig.~\ref{Fig:1}(b), our experiment is carried out on a $^{40}\text{Ca}^{+}$ ion confined in a five-electrode blade Paul trap, where the trapped frequencies of the trap along three directions are corresponding to $\{\omega_{x},\omega_{y},\omega_{z}\}/2\pi = \{1.89,1.85,0.36\}$~MHz, and the z-trap axis is defined along the weakest trapping direction. The magnetic field $B_0$ applied along the 45$^{\rm o}$ direction with the z-axis defines the quantized $z$-axis, and splits the two sub-levels of the ground state as the two-level system, encoded by $ |g\rangle\equiv|4^2 S_{1/2}, m_J = -1/2\rangle$ and $|e\rangle\equiv|4^2 S_{1/2}, m_J = +1/2\rangle$ with $ m_J$ denoting the magnetic quantum number. Two circularly polarized $\sigma_{\pm}$-397~nm laser beams with Rabi frequencies $\Omega_{g,e}$ are incident symmetrically along the magnetic field direction to drive the electric dipole transitions of $\lvert g\rangle \leftrightarrow \lvert p_1\rangle$ and $\lvert e\rangle\leftrightarrow\lvert p_2\rangle$ ($\lvert p_{1,2}\rangle\equiv \lvert 4^{2}P_{1/2}, m_J=\pm 1/2\rangle$), respectively, constructing a dual-dissipative channel. The 729-nm detection light, perpendicular to $z$-axis, is used to realize the high-fidelity state readout by shelving the ion out of the $|4^2S_{1/2}\rangle\leftrightarrow |4^2P_{1/2}\rangle$ cyclic fluorescence transition. To suppress the operator and detection errors induced by thermal phonons, the auxiliary laser beams, including 866-nm and 854-nm lasers, are placed at the secondary incident ports to provide the  sub-Doppler cooling and extra transition paths between the sub-levels of metastable $\lvert 3D_{5/2}\rangle$ and excited state $\lvert 4P_{3/2}\rangle$.  Furthermore, we use an control group of acousto-optic modulator and field-programmable gate array to rapidly adjust dissipative rates through fast switching the power of lasers. 

\begin{figure*}[hpbt]
\centering
 \includegraphics[width=0.95\linewidth]{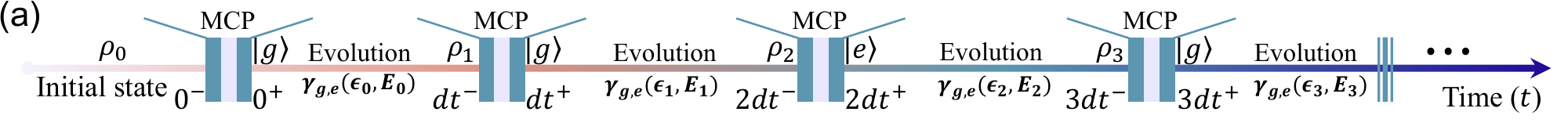}
 \includegraphics[width=0.95\linewidth]{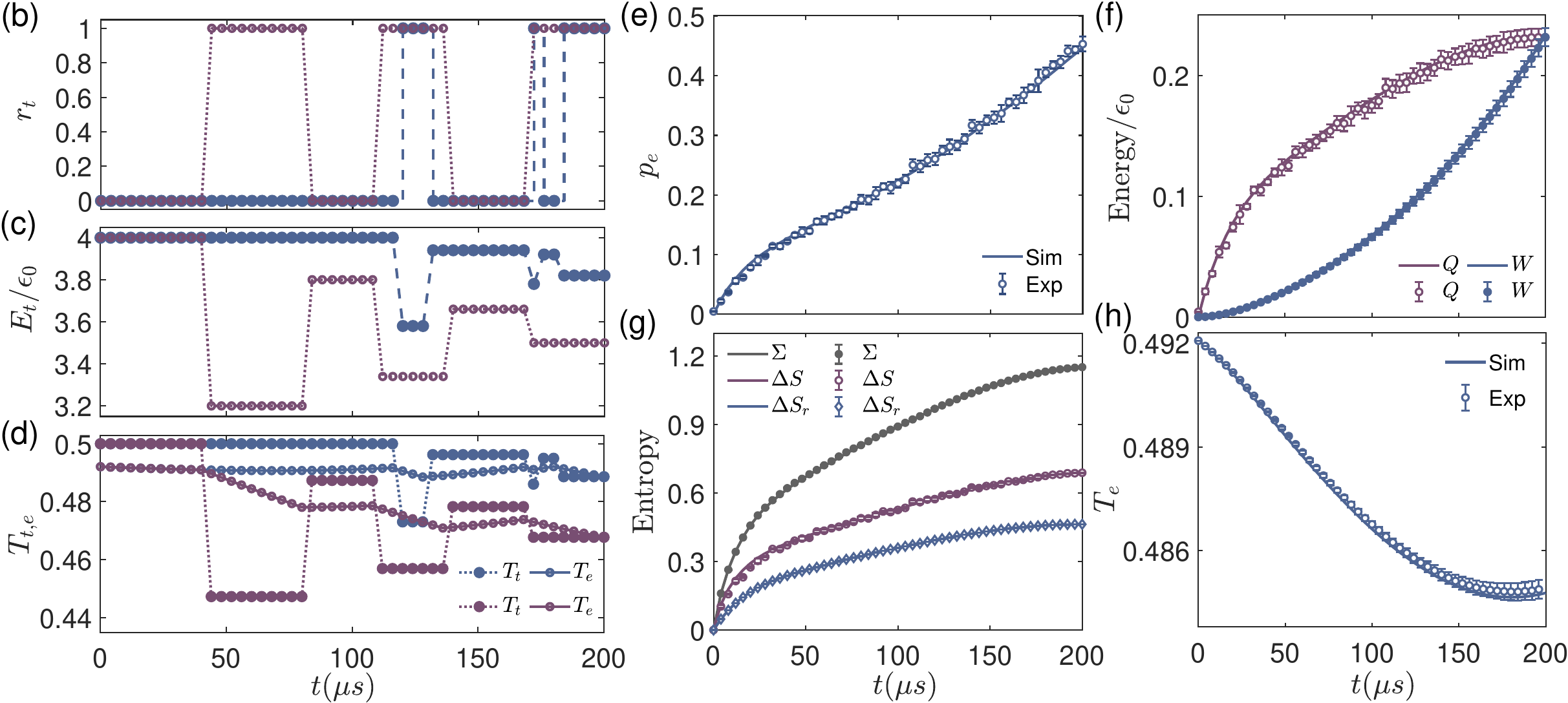}
\caption{The experimental observation of FSST. (a) Scheme of the real-time feedback measurement method of quantum stochastic jump trajectory, where the time internal step $dt = 2~\mu\text{s}$ in the following experiment and MCP denotes the measurement-cooling-preparation operators.  (b-d) Two typical measured stochastic thermodynamic jump trajectories of population $r_t$, reservoir energy $E_t$, and the corresponding temperature $T_t$ and entropy temperature $T_e$ of heat reservoir, respectively. (e-h) The ensemble average dynamics of population in the upper state $\lvert e\rangle$, the extracted work $W$ of system and released heat $Q$ of reservoir, the entropy increase of system ($\Delta S$), reservoir ($\Delta S_r$) and total entropy production ($\Sigma$), and the entropy temperature $T_e$, where the solid curves and dot data are obtained by the numerical simulation of SME and experimental results, respectively (similar in the following figures). Here the initial state is $|g\rangle$, dissipative rate $\gamma_{0} = 50~\mathrm{kHz}$, control speed $v=\gamma_0/10$, and initial energy (states density, temperature) of reservoir is $E_0 = 4\epsilon_0$ ($C=32\epsilon_0$), giving the initial temperature $T_0 =0.5$.}
\label{Fig:2}
\end{figure*}
    
In our experiment, the effective dissipative rates of dual-dissipative channel are real-time regulated by controlling the Rabi frequencies of two 397-nm lasers according to the relation $\gamma_{k}(t)=\Omega_k(t)^2/3\Gamma$ with $k=g,e$ and the dissipative rate of excited state as $\Gamma/2\pi=22.4$~MHz (see the End Matter). To simulate the effective dynamics of heat reservoir, we must control the dissipative rates to satisfy the detailed balance condition, i.e., keeping $\gamma_g/\gamma_e=e^{-\beta_t \epsilon_t}$ with the inverse temperature $\beta_t=1/T_t$, which thus restores to the Fermi distribution. For the positive two-level energy and temperature reservoir, i.e., $\epsilon_t,T_t\geq 0$, it makes $f(\epsilon_t,E_t) \leq 0.5$ and the populations of transient quasi-equilibrium state satisfy $P_e(t)/P_g(t) = \gamma_g(t)/\gamma_e(t)  \leq 1$. In the adiabatic limit, the final state of system evolves to the equilibrium state with $P_g^s=1/(1+e^{\epsilon_f/k_bT_f})$, specially, giving $P_g^s=0.5$ if the final energy of two-level system is zero, i.e., $\epsilon_f=0$. 

\textit{Demonstration of FSST\text{---}}According to the SME, as shown in Fig.~\ref{Fig:2}(a), we experimentally develop a stochastic jump trajectory measurement method, where the initial state of system is first prepared in the state $\rho_0$, and then depending on measurement result, the evolutionary trajectory starts by probabilistically prepare the system in the lower state $|g\rangle$ or upper state $|e\rangle$ through the state preparation operations. Subsequently, it evolves for a fixed time interval $dt$ under a dual-dissipative channel with the initial dissipative rates $\gamma_{g,e}(\epsilon_0,E_0)$ determined by the initial energies ($\epsilon_0,E_0$) of system and reservoir, following which, a projection measurement is applied to detect the state of system that if the result is 0, the system is prepared in $|g\rangle$ through the state preparation operations, otherwise, it is prepared in $|e\rangle$. Since the fluorescence measurement largely heats the vibration of ion and leads to the decrease of spin operator fidelity, an auxiliary cooling process before the state preparation operations is applied to remove this heating effect. Moving on, we update the dissipative rates to $\gamma_{g,e}(\epsilon_1,E_1)$ conditionally depending on the measurement result 0 or 1, and then drive system to evolve under these new dissipative rates for the second time interval $dt$. This process is repeated by $N=\tau/dt$ times with $\tau$ denoting the total duration, and the stochastic thermodynamic jump trajectories are obtained by the sequence of measurement results and feed-back renewed energies of system and reservoir.

In Fig.~\ref{Fig:2}(b-h), we experimentally observe the FSST based on above measurement method. We first fix the initial state of ion in the lower state $|g\rangle$, and then steer the system to evolve under a finite-size reservoir with the limited energy and heat capacity, where the energy of system is linearly controlled as $\epsilon_t=\epsilon_0 (1-vt)$ with the speed $v$. When there is a quanta of energy exchanged between the system and reservoir, as shown in Fig.~\ref{Fig:2}(b-d), the state of system jumps ($r_t$), meanwhile, the limited size of reservoir induces the jump of energy ($E_t$), thus leading the fluctuation of transient temperature. Besides, it shows that the jumps occur $n=\gamma_0\tau/2$ times on average in an evolution trajectory. In Fig.~\ref{Fig:2}(d,h), we show an emerging entropy temperature provided in~\cite{Moreira2023}, i.e., $T_e=\epsilon_t[\ln(\gamma_e(\epsilon_t,\mathcal{E}_t-\epsilon_t)/\gamma_g(\epsilon_t,\mathcal{E}_t))]^{-1}$ with the system energy total energy $\mathcal{E}_t=E_t+\epsilon_t r_t$, to determine the reservoir stochastic entropy changes along a given trajectory. Compared with the actual temperature $T_t$, the entropy temperature not only gives a continuous description with jumps when the quanta of energy is exchanged, but also acts as an entropy to characterize the entropy production as $\Sigma=\Delta S-\mathsf{E}[\int_{r_t}dq(t)/T_e(t) ]$, where $\Delta S$ denotes the change of system entropy and $q(t)$ is stochastic heat flux along the trajectory $r_t$. Besides, the results also show that the entropy production always increases as the evolution [see Fig.~\ref{Fig:2}(g)], and the heat absorption from the reservoir is completely converted into work at the end of control process [see Fig.~\ref{Fig:2}(f)] due to no other energy injected or extra energy dissipation. However, the finite-size effect and finite-speed nonadiabaticity limit the work less than the upper bound $\epsilon_0/2$.
 
\begin{figure}[htpb]
  \centering
 \includegraphics[width=0.99\linewidth]{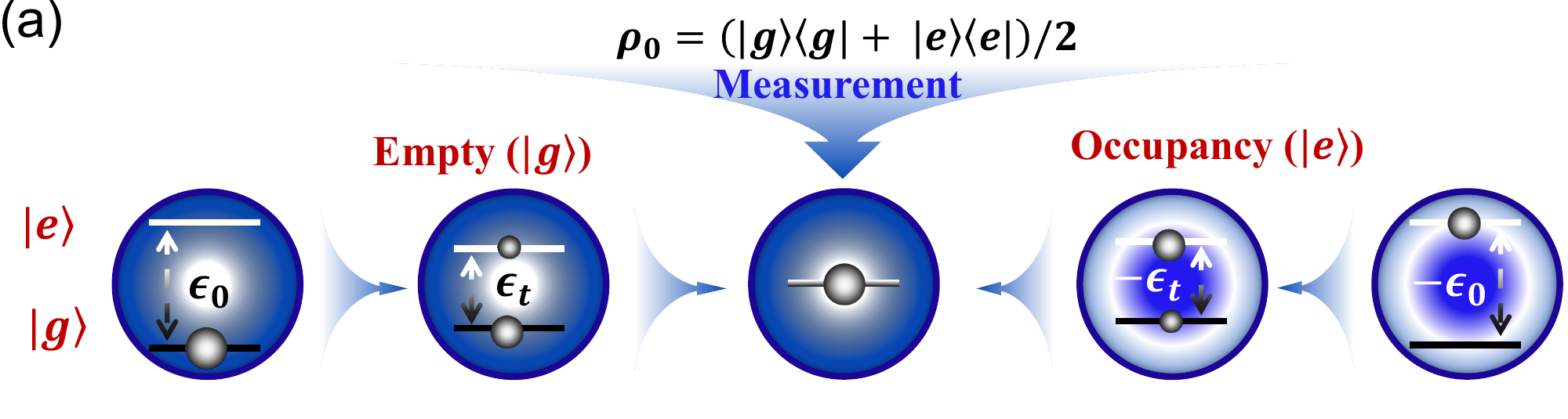}
  \includegraphics[width=0.99\linewidth]{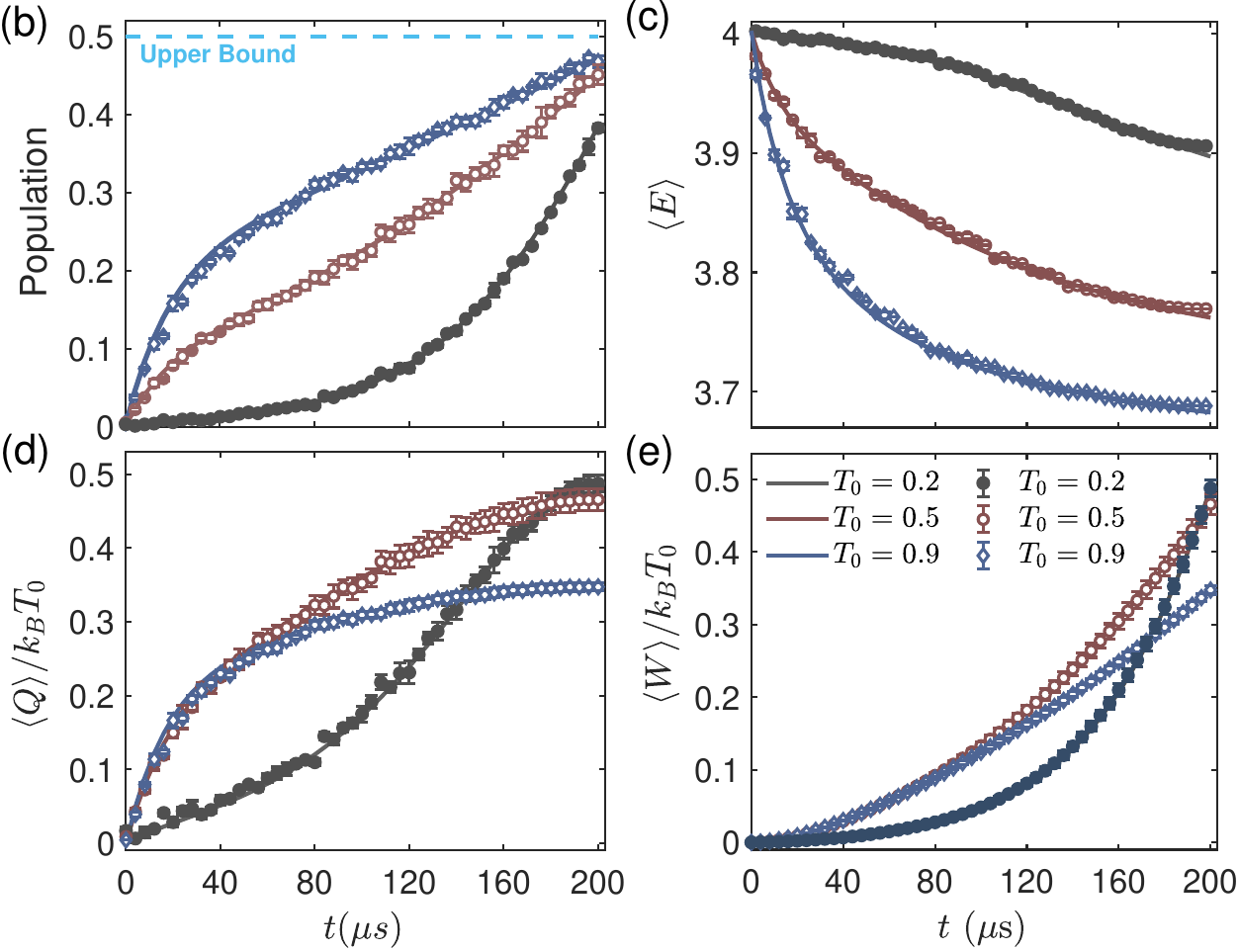}
  \caption{(a) The scheme of Szil{\'a}rd engine control protocol under the finite-size reservoir. (b-e) The evolution of ensemble average population in the $|e\rangle$ state, reservoir energy, absorbed heat and output work by the system under the Szil{\'a}rd engine protocol for different initial temperatures of reservoir $T_0$. Here control speed $v=\gamma_0/10$, initial energy $E_0=4\epsilon_0$, and states density $C=2E_0/T_0^2$.}
\label{Fig3}
\end{figure}

\textit{Finite-size information-to-work\text{---}}As shown in Fig.~\ref{Fig3}(a), we apply the FSST to the Szil{\'a}rd engine model to analyse the information-to-work conversion under the finite-size reservoir. For the Szil{\'a}rd engine protocol, the system is initialized in the maximally mixed state with a zero energy split, and the initial energy of reservoir is fixed to $E_0$. A measurement is then applied to acquire the information of system's state, and a following feedback control is implemented according to the measurement result: (i) If the system is empty, i.e., in the \(|g\rangle\) state, the level energy is instantaneously increased to $\epsilon_0$, and thereafter quasistatically taken back to zero; (ii) If the system is occupied, i.e., in the  \(|e\rangle\) state, the level energy is instantaneously decreased to $-\epsilon_0$, and thereafter quasistatically increased back to zero. Therefore, the energy of system keeps unchanged after both the measurement and feedback control, while the entropy first decreases from $\ln 2$ to zero, and then increases from zero to $\ln 2$, during which the system converts the heat, absorbed from the reservoir, into the work. 

The finite-size reservoir is marked by two independent parameters, i.e., two of the initial energy $E_0$, state density $C$ and the initial temperature, which are linked by the relation $T_0=\sqrt{2E_0/C}$. In Fig.~\ref{Fig3}(b-e), we experimentally demonstrate the information-to-work of finite-size Szil{\'a}rd engine equipped with the finite-size reservoir. Despite the initial energy of reservoir being well defined, the final energy is a stochastic quantity and the fluctuation of energy makes the increase of entropy lower than the bound $\ln 2$, which can be witnessed by the final population smaller than 0.5 in Fig.~\ref{Fig3}(b), leading to the Landauer's bound (LB) $k_BT\ln 2$ unsaturated [see Fig.~\ref{Fig3}(d,e)], even in the quasistatic limit~\cite{SM}. Besides, since the system and reservoir form a closed composite system, as shown in Fig.~\ref{Fig3}(d,e), the absorbed heat is completely converted into the work at the end of control process, together with the work always increasing with $T_0$ [see Fig.~\ref{Fig3}(c)] due to the gradual flat of Fermi distribution.

\begin{figure}[hpbt]
\centering
\includegraphics[width=1\linewidth]{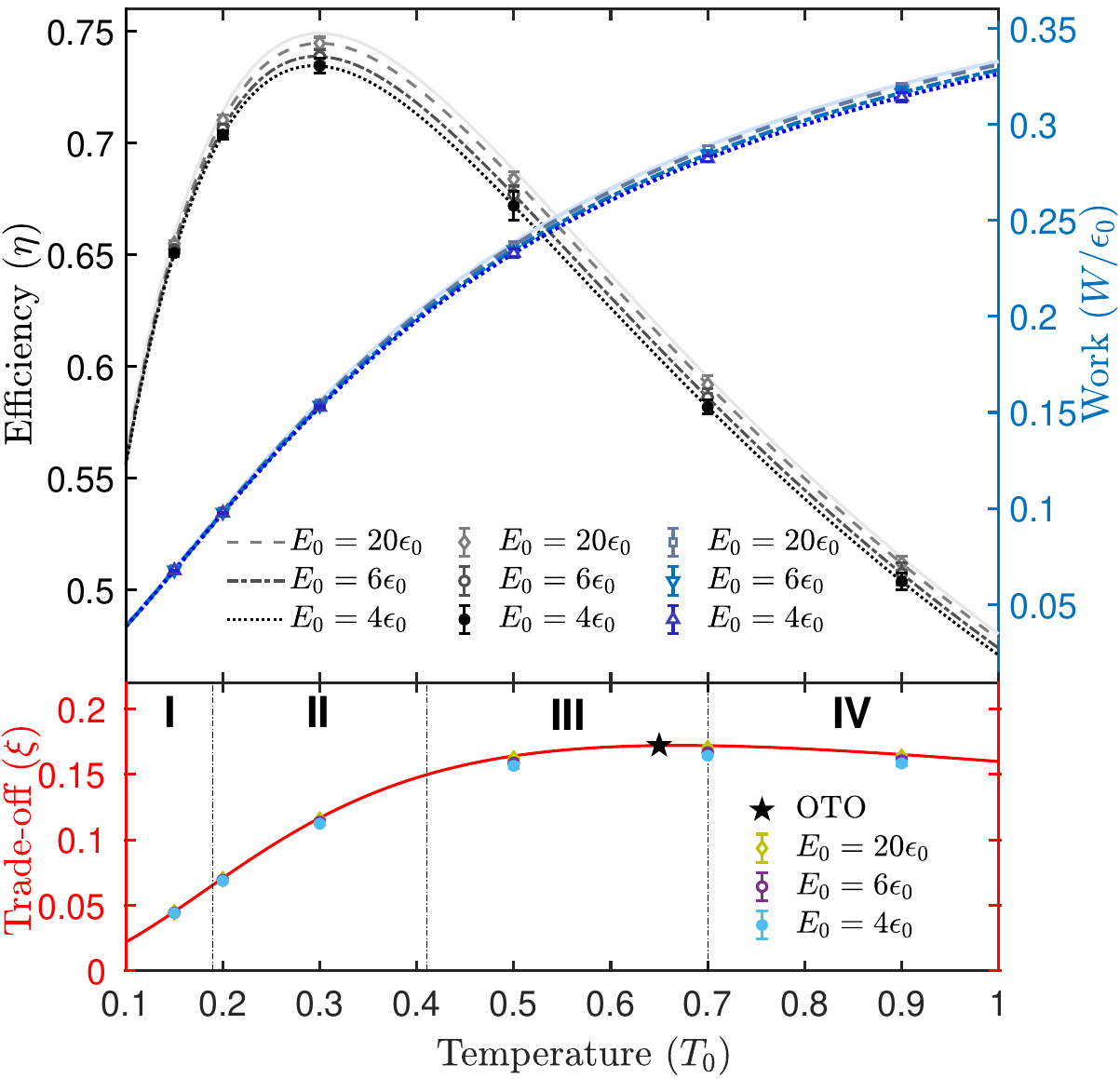}
\caption{Upper panel: The conversion efficiency and work output of finite-size Szil{\'a}rd engine under different initial temperature $T_0$ and reservoir's energy $E_0$, where the optimal temperature of efficiency is obtained at $T_{\rm opt}=0.3$. Lower panel: The trade-off parameter ($\xi$) of efficiency-to-work, where the I, II, III and IV denote the regions of low work-efficiency, high efficiency, trade-off and high work, respectively, and the black star ($T_{\rm OTO}=0.65$) denote the position of optimal trade-off. 
Here the solid curves are obtained at $E_0=\infty$, and the parameters are selected as $\epsilon_0 = 1$ and $v = \gamma_0 / 10$. }
\label{Fig4}
\end{figure}

For a given initial energy $E_0$ of reservoir, as shown in Fig.~\ref{Fig4}, the finite-size effect of temperature makes the conversion efficiency ($\eta=W/k_BT_0\ln 2$) of information-to-work demonstrate a featured temperature-dependence, where for the overlarge temperature accompanied by a much larger LB, the limited work by the finite-size reservoir makes the conversion efficiency linearly decrease as the increase of temperature, however, for the oversmall temperature accompanied by a much larger fluctuation of Fermi distribution, it exponentially decreases the work as the decrease of temperature, thus making the conversion efficiency fast decrease. Thus, there is an optimal temperature ($T_{\rm opt}=0.3$) to reach the maximal conversion efficiency. Different from the efficiency, the smaller fluctuation of Fermi distribution always makes the work increase with temperature. To further obtain a trade-off relation of conversion efficiency and work, we define a trade-off parameter $\xi=\eta W$ and further classify the finite-size effect of temperature into four regions according to it (see the lower panel of Fig.~\ref{Fig4}), where an optimal trade-off selection can be obtained at $T_{\rm OTO}=0.65$.

Then considering the finite-size effect of energy (see Fig.~\ref{Fig4}), it demonstrates that both the conversion efficiency and work only show a slightly increase as the increase of $E_0$ and the infinite energy also doesn't essentially improve them. The reason originates from the indistinctive energy-dependence of Fermi distribution for a given temperature $T_0$. Therefore, from both the effects of energy and temperature, we can regard the temperature as the primary characteristic parameter of reservoir for the finite-size reservoir, and the effect of finite-size always limits the conversion efficiency not exceeding the corresponding infinite-size limit. Figure~\ref{Fig4} also shows a large deviation from saturating the LB, where the maximal conversion efficiency $\eta=0.767(14)$ much lower than the LB $\eta_{\rm LB}=1$. Since controlling the parameters of reservoir no longer significantly improve the efficiency, we further approach the LB by increasing the adiabaticity of stochastic process, i.e., decreasing the control speed [see the End Matter]. In the quasistatic limit, the efficiency reaches its maximum, however, the finite-size effect of reservoir still makes the maximal efficiency be temperature-dependent and lower than the LB, where the LB can only be asymptotically obtained at a small reservoir's temperature~\cite{SM}.
      
\textit{Conclusions\text{---}}In conclusion, we have experimentally studied the finite-size stochastic process in a trapped ion system equipped with a finite-size heat reservoir, and further applied it to analyse the finite-size effect of information-to-work in the Szil{\'a}rd heat engine. By using the real-time feedback measurement method, we have demonstrated the finite-size quantum stochastic jump trajectory of population and entropy temperature, and show that the heat absorption from the finite-size reservoir can be fully converted into work. By applying to the finite-size Szil{\'a}rd heat engine, we have observed the size-limited conversion efficiency of information-to-work, where the finite energy and state density of reservoir limits the conversion efficiency of information-to-work lower than the Landauer's bound, meanwhile, different from the infinite reservoir the conversion efficiency shows an obvious temperature-dependence, meanwhile, an optimal trade-off is observed at a moderate temperature for efficiency and work. These results provide a new experimental basis for the finite-size optimal design of stochastic thermodynamics and lay the foundation for future applications in the fields of nanoscale energy conversion and information processing.  
     
\section*{Acknowledgments}
This work is supported by Cross-disciplinary Innovative Research Group Project of Henan Province under Grant No. 232300421004, National Natural Science Foundation of China under Grant Nos. T2650188, U26D8004, 92676111, 12322410, U24A2015, 12374466, 12504591, by Natural Science Foundation of Henan Province under Grant Nos. 242300421212, 252300421207, 252300421081, and by the China Postdoctoral Science Foundation under Grants No. BX20250179. 
	
			
	\bibliography{reference}

\begin{thebibliography}{60}%
\makeatletter
\providecommand \@ifxundefined [1]{%
 \@ifx{#1\undefined}
}%
\providecommand \@ifnum [1]{%
 \ifnum #1\expandafter \@firstoftwo
 \else \expandafter \@secondoftwo
 \fi
}%
\providecommand \@ifx [1]{%
 \ifx #1\expandafter \@firstoftwo
 \else \expandafter \@secondoftwo
 \fi
}%
\providecommand \natexlab [1]{#1}%
\providecommand \enquote  [1]{``#1''}%
\providecommand \bibnamefont  [1]{#1}%
\providecommand \bibfnamefont [1]{#1}%
\providecommand \citenamefont [1]{#1}%
\providecommand \href@noop [0]{\@secondoftwo}%
\providecommand \href [0]{\begingroup \@sanitize@url \@href}%
\providecommand \@href[1]{\@@startlink{#1}\@@href}%
\providecommand \@@href[1]{\endgroup#1\@@endlink}%
\providecommand \@sanitize@url [0]{\catcode `\\12\catcode `\$12\catcode
  `\&12\catcode `\#12\catcode `\^12\catcode `\_12\catcode `\%12\relax}%
\providecommand \@@startlink[1]{}%
\providecommand \@@endlink[0]{}%
\providecommand \url  [0]{\begingroup\@sanitize@url \@url }%
\providecommand \@url [1]{\endgroup\@href {#1}{\urlprefix }}%
\providecommand \urlprefix  [0]{URL }%
\providecommand \Eprint [0]{\href }%
\providecommand \doibase [0]{https://doi.org/}%
\providecommand \selectlanguage [0]{\@gobble}%
\providecommand \bibinfo  [0]{\@secondoftwo}%
\providecommand \bibfield  [0]{\@secondoftwo}%
\providecommand \translation [1]{[#1]}%
\providecommand \BibitemOpen [0]{}%
\providecommand \bibitemStop [0]{}%
\providecommand \bibitemNoStop [0]{.\EOS\space}%
\providecommand \EOS [0]{\spacefactor3000\relax}%
\providecommand \BibitemShut  [1]{\csname bibitem#1\endcsname}%
\let\auto@bib@innerbib\@empty
\bibitem [{\citenamefont {Seifert}(2005)}]{Seifert2005}%
  \BibitemOpen
  \bibfield  {author} {\bibinfo {author} {\bibfnamefont {U.}~\bibnamefont
  {Seifert}},\ }\bibfield  {title} {\bibinfo {title} {Entropy production along
  a stochastic trajectory and an integral fluctuation theorem},\ }\href
  {https://doi.org/10.1103/PhysRevLett.95.040602} {\bibfield  {journal}
  {\bibinfo  {journal} {Phys. Rev. Lett.}\ }\textbf {\bibinfo {volume} {95}},\
  \bibinfo {pages} {040602} (\bibinfo {year} {2005})}\BibitemShut {NoStop}%
\bibitem [{\citenamefont {Leggio}\ \emph {et~al.}(2013)\citenamefont {Leggio},
  \citenamefont {Napoli}, \citenamefont {Messina},\ and\ \citenamefont
  {Breuer}}]{Leggio2013}%
  \BibitemOpen
  \bibfield  {author} {\bibinfo {author} {\bibfnamefont {B.}~\bibnamefont
  {Leggio}}, \bibinfo {author} {\bibfnamefont {A.}~\bibnamefont {Napoli}},
  \bibinfo {author} {\bibfnamefont {A.}~\bibnamefont {Messina}},\ and\ \bibinfo
  {author} {\bibfnamefont {H.-P.}\ \bibnamefont {Breuer}},\ }\bibfield  {title}
  {\bibinfo {title} {Entropy production and information fluctuations along
  quantum trajectories},\ }\href {https://doi.org/10.1103/PhysRevA.88.042111}
  {\bibfield  {journal} {\bibinfo  {journal} {Phys. Rev. A}\ }\textbf {\bibinfo
  {volume} {88}},\ \bibinfo {pages} {042111} (\bibinfo {year}
  {2013})}\BibitemShut {NoStop}%
\bibitem [{\citenamefont {Seifert}(2012)}]{Seifert2012}%
  \BibitemOpen
  \bibfield  {author} {\bibinfo {author} {\bibfnamefont {U.}~\bibnamefont
  {Seifert}},\ }\bibfield  {title} {\bibinfo {title} {Stochastic
  thermodynamics, fluctuation theorems and molecular machines},\ }\href
  {https://doi.org/10.1088/0034-4885/75/12/126001} {\bibfield  {journal}
  {\bibinfo  {journal} {Rep. Prog. Phys.}\ }\textbf {\bibinfo {volume} {75}},\
  \bibinfo {pages} {126001} (\bibinfo {year} {2012})}\BibitemShut {NoStop}%
\bibitem [{\citenamefont {Harris}\ and\ \citenamefont
  {Sch{\"u}tz}(2007)}]{Harris2007}%
  \BibitemOpen
  \bibfield  {author} {\bibinfo {author} {\bibfnamefont {R.~J.}\ \bibnamefont
  {Harris}}\ and\ \bibinfo {author} {\bibfnamefont {G.~M.}\ \bibnamefont
  {Sch{\"u}tz}},\ }\bibfield  {title} {\bibinfo {title} {Fluctuation theorems
  for stochastic dynamics},\ }\href
  {https://doi.org/10.1088/1742-5468/2007/07/P07020} {\bibfield  {journal}
  {\bibinfo  {journal} {J. Stat. Mech.}\ }\textbf {\bibinfo {volume} {2007}},\
  \bibinfo {pages} {P07020} (\bibinfo {year} {2007})}\BibitemShut {NoStop}%
\bibitem [{\citenamefont {Strasberg}(2019)}]{Strasberg2022}%
  \BibitemOpen
  \bibfield  {author} {\bibinfo {author} {\bibfnamefont {P.}~\bibnamefont
  {Strasberg}},\ }\bibfield  {title} {\bibinfo {title} {Operational approach to
  quantum stochastic thermodynamics},\ }\href
  {https://doi.org/10.1103/PhysRevE.100.022127} {\bibfield  {journal} {\bibinfo
   {journal} {Phys. Rev. E}\ }\textbf {\bibinfo {volume} {100}},\ \bibinfo
  {pages} {022127} (\bibinfo {year} {2019})}\BibitemShut {NoStop}%
\bibitem [{\citenamefont {Esposito}\ \emph {et~al.}(2009)\citenamefont
  {Esposito}, \citenamefont {Harbola},\ and\ \citenamefont
  {Mukamel}}]{Esposito2009}%
  \BibitemOpen
  \bibfield  {author} {\bibinfo {author} {\bibfnamefont {M.}~\bibnamefont
  {Esposito}}, \bibinfo {author} {\bibfnamefont {U.}~\bibnamefont {Harbola}},\
  and\ \bibinfo {author} {\bibfnamefont {S.}~\bibnamefont {Mukamel}},\
  }\bibfield  {title} {\bibinfo {title} {Nonequilibrium fluctuations,
  fluctuation theorems, and counting statistics in quantum systems},\ }\href
  {https://doi.org/10.1103/RevModPhys.81.1665} {\bibfield  {journal} {\bibinfo
  {journal} {Rev. Mod. Phys.}\ }\textbf {\bibinfo {volume} {81}},\ \bibinfo
  {pages} {1665} (\bibinfo {year} {2009})}\BibitemShut {NoStop}%
\bibitem [{\citenamefont {Van~den Broeck}\ and\ \citenamefont
  {Esposito}(2015)}]{VanDenBroeck2015}%
  \BibitemOpen
  \bibfield  {author} {\bibinfo {author} {\bibfnamefont {C.}~\bibnamefont
  {Van~den Broeck}}\ and\ \bibinfo {author} {\bibfnamefont {M.}~\bibnamefont
  {Esposito}},\ }\bibfield  {title} {\bibinfo {title} {Ensemble and trajectory
  thermodynamics: A brief introduction},\ }\href
  {https://doi.org/10.1016/j.physa.2014.04.035} {\bibfield  {journal} {\bibinfo
   {journal} {Physica A}\ }\textbf {\bibinfo {volume} {418}},\ \bibinfo {pages}
  {6} (\bibinfo {year} {2015})}\BibitemShut {NoStop}%
\bibitem [{\citenamefont {Crooks}(1999)}]{Crooks1999}%
  \BibitemOpen
  \bibfield  {author} {\bibinfo {author} {\bibfnamefont {G.~E.}\ \bibnamefont
  {Crooks}},\ }\bibfield  {title} {\bibinfo {title} {Entropy production
  fluctuation theorem and the nonequilibrium work relation for free energy
  differences},\ }\href {https://doi.org/10.1103/PhysRevE.60.2721} {\bibfield
  {journal} {\bibinfo  {journal} {Phys. Rev. E}\ }\textbf {\bibinfo {volume}
  {60}},\ \bibinfo {pages} {2721} (\bibinfo {year} {1999})}\BibitemShut
  {NoStop}%
\bibitem [{\citenamefont {Schmiedl}\ and\ \citenamefont
  {Seifert}(2007)}]{Schmiedl2007}%
  \BibitemOpen
  \bibfield  {author} {\bibinfo {author} {\bibfnamefont {T.}~\bibnamefont
  {Schmiedl}}\ and\ \bibinfo {author} {\bibfnamefont {U.}~\bibnamefont
  {Seifert}},\ }\bibfield  {title} {\bibinfo {title} {Stochastic thermodynamics
  of chemical reaction networks},\ }\href {https://doi.org/10.1063/1.2428297}
  {\bibfield  {journal} {\bibinfo  {journal} {J. Chem. Phys.}\ }\textbf
  {\bibinfo {volume} {126}},\ \bibinfo {pages} {044101} (\bibinfo {year}
  {2007})}\BibitemShut {NoStop}%
\bibitem [{\citenamefont {Rao}\ and\ \citenamefont {Esposito}(2016)}]{Rao2016}%
  \BibitemOpen
  \bibfield  {author} {\bibinfo {author} {\bibfnamefont {R.}~\bibnamefont
  {Rao}}\ and\ \bibinfo {author} {\bibfnamefont {M.}~\bibnamefont {Esposito}},\
  }\bibfield  {title} {\bibinfo {title} {Nonequilibrium thermodynamics of
  chemical reaction networks: Wisdom from stochastic thermodynamics},\ }\href
  {https://doi.org/10.1103/PhysRevX.6.041064} {\bibfield  {journal} {\bibinfo
  {journal} {Phys. Rev. X}\ }\textbf {\bibinfo {volume} {6}},\ \bibinfo {pages}
  {041064} (\bibinfo {year} {2016})}\BibitemShut {NoStop}%
\bibitem [{\citenamefont {Rao}\ and\ \citenamefont {Esposito}(2018)}]{Rao2018}%
  \BibitemOpen
  \bibfield  {author} {\bibinfo {author} {\bibfnamefont {R.}~\bibnamefont
  {Rao}}\ and\ \bibinfo {author} {\bibfnamefont {M.}~\bibnamefont {Esposito}},\
  }\bibfield  {title} {\bibinfo {title} {Conservation laws and work fluctuation
  relations in chemical reaction networks},\ }\href
  {https://doi.org/10.1063/1.5042253} {\bibfield  {journal} {\bibinfo
  {journal} {J. Chem. Phys.}\ }\textbf {\bibinfo {volume} {149}},\ \bibinfo
  {pages} {245101} (\bibinfo {year} {2018})}\BibitemShut {NoStop}%
\bibitem [{\citenamefont {Sagawa}\ and\ \citenamefont
  {Ueda}(2010)}]{SagawaUeda2010}%
  \BibitemOpen
  \bibfield  {author} {\bibinfo {author} {\bibfnamefont {T.}~\bibnamefont
  {Sagawa}}\ and\ \bibinfo {author} {\bibfnamefont {M.}~\bibnamefont {Ueda}},\
  }\bibfield  {title} {\bibinfo {title} {Generalized jarzynski equality under
  nonequilibrium feedback control},\ }\href
  {https://doi.org/10.1103/PhysRevLett.104.090602} {\bibfield  {journal}
  {\bibinfo  {journal} {Phys. Rev. Lett.}\ }\textbf {\bibinfo {volume} {104}},\
  \bibinfo {pages} {090602} (\bibinfo {year} {2010})}\BibitemShut {NoStop}%
\bibitem [{\citenamefont {Parrondo}(2015)}]{Parrondo2015}%
  \BibitemOpen
  \bibfield  {author} {\bibinfo {author} {\bibfnamefont {J.~M.~R.}\
  \bibnamefont {Parrondo}},\ }\bibfield  {title} {\bibinfo {title}
  {Thermodynamics of information},\ }\href {https://doi.org/10.1038/nphys3230}
  {\bibfield  {journal} {\bibinfo  {journal} {Nat. Phys.}\ }\textbf {\bibinfo
  {volume} {11}},\ \bibinfo {pages} {131} (\bibinfo {year} {2015})}\BibitemShut
  {NoStop}%
\bibitem [{\citenamefont {Barker}\ \emph {et~al.}(2022)\citenamefont {Barker},
  \citenamefont {Scandi}, \citenamefont {Lehmann}, \citenamefont {Thelander},
  \citenamefont {Dick}, \citenamefont {Perarnau-Llobet},\ and\ \citenamefont
  {Maisi}}]{Barker2022}%
  \BibitemOpen
  \bibfield  {author} {\bibinfo {author} {\bibfnamefont {D.}~\bibnamefont
  {Barker}}, \bibinfo {author} {\bibfnamefont {M.}~\bibnamefont {Scandi}},
  \bibinfo {author} {\bibfnamefont {S.}~\bibnamefont {Lehmann}}, \bibinfo
  {author} {\bibfnamefont {C.}~\bibnamefont {Thelander}}, \bibinfo {author}
  {\bibfnamefont {K.~A.}\ \bibnamefont {Dick}}, \bibinfo {author}
  {\bibfnamefont {M.}~\bibnamefont {Perarnau-Llobet}},\ and\ \bibinfo {author}
  {\bibfnamefont {V.~F.}\ \bibnamefont {Maisi}},\ }\bibfield  {title} {\bibinfo
  {title} {Experimental verification of the work fluctuation-dissipation
  relation for information-to-work conversion},\ }\href
  {https://doi.org/10.1103/PhysRevLett.128.040602} {\bibfield  {journal}
  {\bibinfo  {journal} {Phys. Rev. Lett.}\ }\textbf {\bibinfo {volume} {128}},\
  \bibinfo {pages} {040602} (\bibinfo {year} {2022})}\BibitemShut {NoStop}%
\bibitem [{\citenamefont {Gour}\ \emph {et~al.}(2015)\citenamefont {Gour},
  \citenamefont {M{\"u}ller}, \citenamefont {Narasimhachar}, \citenamefont
  {Spekkens},\ and\ \citenamefont {Halpern}}]{Gour2015}%
  \BibitemOpen
  \bibfield  {author} {\bibinfo {author} {\bibfnamefont {G.}~\bibnamefont
  {Gour}}, \bibinfo {author} {\bibfnamefont {M.~P.}\ \bibnamefont
  {M{\"u}ller}}, \bibinfo {author} {\bibfnamefont {V.}~\bibnamefont
  {Narasimhachar}}, \bibinfo {author} {\bibfnamefont {R.~W.}\ \bibnamefont
  {Spekkens}},\ and\ \bibinfo {author} {\bibfnamefont {N.~Y.}\ \bibnamefont
  {Halpern}},\ }\bibfield  {title} {\bibinfo {title} {The resource theory of
  informational nonequilibrium in thermodynamics},\ }\href
  {https://doi.org/10.1016/j.physrep.2015.04.003} {\bibfield  {journal}
  {\bibinfo  {journal} {Phys. Rep.}\ }\textbf {\bibinfo {volume} {583}},\
  \bibinfo {pages} {1} (\bibinfo {year} {2015})}\BibitemShut {NoStop}%
\bibitem [{\citenamefont {Yan}\ \emph {et~al.}(2024)\citenamefont {Yan},
  \citenamefont {Bu}, \citenamefont {Zeng}, \citenamefont {Zhang},
  \citenamefont {Cui}, \citenamefont {Zhou}, \citenamefont {Su}, \citenamefont
  {Chen}, \citenamefont {Wang}, \citenamefont {Chen},\ and\ \citenamefont
  {Feng}}]{yan2024}%
  \BibitemOpen
  \bibfield  {author} {\bibinfo {author} {\bibfnamefont {L.~L.}\ \bibnamefont
  {Yan}}, \bibinfo {author} {\bibfnamefont {J.~T.}\ \bibnamefont {Bu}},
  \bibinfo {author} {\bibfnamefont {Q.}~\bibnamefont {Zeng}}, \bibinfo {author}
  {\bibfnamefont {K.}~\bibnamefont {Zhang}}, \bibinfo {author} {\bibfnamefont
  {K.~F.}\ \bibnamefont {Cui}}, \bibinfo {author} {\bibfnamefont
  {F.}~\bibnamefont {Zhou}}, \bibinfo {author} {\bibfnamefont {S.~L.}\
  \bibnamefont {Su}}, \bibinfo {author} {\bibfnamefont {L.}~\bibnamefont
  {Chen}}, \bibinfo {author} {\bibfnamefont {J.}~\bibnamefont {Wang}}, \bibinfo
  {author} {\bibfnamefont {G.}~\bibnamefont {Chen}},\ and\ \bibinfo {author}
  {\bibfnamefont {M.}~\bibnamefont {Feng}},\ }\bibfield  {title} {\bibinfo
  {title} {Experimental verification of demon-involved fluctuation theorems},\
  }\href {https://doi.org/10.1103/PhysRevLett.133.090402} {\bibfield  {journal}
  {\bibinfo  {journal} {Phys. Rev. Lett.}\ }\textbf {\bibinfo {volume} {133}},\
  \bibinfo {pages} {090402} (\bibinfo {year} {2024})}\BibitemShut {NoStop}%
\bibitem [{\citenamefont {Toyabe}\ \emph {et~al.}(2010)\citenamefont {Toyabe},
  \citenamefont {Sagawa}, \citenamefont {Ueda}, \citenamefont {Muneyuki},\ and\
  \citenamefont {Sano}}]{Toyabe2010}%
  \BibitemOpen
  \bibfield  {author} {\bibinfo {author} {\bibfnamefont {S.}~\bibnamefont
  {Toyabe}}, \bibinfo {author} {\bibfnamefont {T.}~\bibnamefont {Sagawa}},
  \bibinfo {author} {\bibfnamefont {M.}~\bibnamefont {Ueda}}, \bibinfo {author}
  {\bibfnamefont {E.}~\bibnamefont {Muneyuki}},\ and\ \bibinfo {author}
  {\bibfnamefont {M.}~\bibnamefont {Sano}},\ }\bibfield  {title} {\bibinfo
  {title} {Experimental demonstration of information-to-energy conversion and
  validation of the generalized jarzynski equality},\ }\href
  {https://doi.org/10.1038/nphys1821} {\bibfield  {journal} {\bibinfo
  {journal} {Nat. Phys.}\ }\textbf {\bibinfo {volume} {6}},\ \bibinfo {pages}
  {988} (\bibinfo {year} {2010})}\BibitemShut {NoStop}%
\bibitem [{\citenamefont {Gallavotti}(2020)}]{Gallavotti2020}%
  \BibitemOpen
  \bibfield  {author} {\bibinfo {author} {\bibfnamefont {G.}~\bibnamefont
  {Gallavotti}},\ }\bibfield  {title} {\bibinfo {title} {Nonequilibrium and
  fluctuation relation},\ }\href {https://doi.org/10.1007/s10955-019-02376-3}
  {\bibfield  {journal} {\bibinfo  {journal} {J. Stat. Phys.}\ }\textbf
  {\bibinfo {volume} {180}},\ \bibinfo {pages} {172} (\bibinfo {year}
  {2020})}\BibitemShut {NoStop}%
\bibitem [{\citenamefont {Melo}\ \emph {et~al.}(2025)\citenamefont {Melo},
  \citenamefont {Duarte~Queir{\'o}s},\ and\ \citenamefont
  {Morgado}}]{Melo2025}%
  \BibitemOpen
  \bibfield  {author} {\bibinfo {author} {\bibfnamefont {P.~B.}\ \bibnamefont
  {Melo}}, \bibinfo {author} {\bibfnamefont {S.~M.}\ \bibnamefont
  {Duarte~Queir{\'o}s}},\ and\ \bibinfo {author} {\bibfnamefont {W.~A.~M.}\
  \bibnamefont {Morgado}},\ }\bibfield  {title} {\bibinfo {title} {Stochastic
  thermodynamics of {Fisher} information},\ }\href
  {https://doi.org/10.1103/PhysRevE.111.014101} {\bibfield  {journal} {\bibinfo
   {journal} {Phys. Rev. E}\ }\textbf {\bibinfo {volume} {111}},\ \bibinfo
  {pages} {014101} (\bibinfo {year} {2025})}\BibitemShut {NoStop}%
\bibitem [{\citenamefont {Yan}\ \emph {et~al.}(2018)\citenamefont {Yan},
  \citenamefont {Xiong}, \citenamefont {Rehan}, \citenamefont {Zhou},
  \citenamefont {Liang}, \citenamefont {Chen}, \citenamefont {Zhang},
  \citenamefont {Yang}, \citenamefont {Ma},\ and\ \citenamefont
  {Feng}}]{yan2018}%
  \BibitemOpen
  \bibfield  {author} {\bibinfo {author} {\bibfnamefont {L.~L.}\ \bibnamefont
  {Yan}}, \bibinfo {author} {\bibfnamefont {T.~P.}\ \bibnamefont {Xiong}},
  \bibinfo {author} {\bibfnamefont {K.}~\bibnamefont {Rehan}}, \bibinfo
  {author} {\bibfnamefont {F.}~\bibnamefont {Zhou}}, \bibinfo {author}
  {\bibfnamefont {D.~F.}\ \bibnamefont {Liang}}, \bibinfo {author}
  {\bibfnamefont {L.}~\bibnamefont {Chen}}, \bibinfo {author} {\bibfnamefont
  {J.~Q.}\ \bibnamefont {Zhang}}, \bibinfo {author} {\bibfnamefont {W.~L.}\
  \bibnamefont {Yang}}, \bibinfo {author} {\bibfnamefont {Z.~H.}\ \bibnamefont
  {Ma}},\ and\ \bibinfo {author} {\bibfnamefont {M.}~\bibnamefont {Feng}},\
  }\bibfield  {title} {\bibinfo {title} {Single-atom demonstration of the
  quantum landauer principle},\ }\href
  {https://doi.org/10.1103/PhysRevLett.120.210601} {\bibfield  {journal}
  {\bibinfo  {journal} {Phys. Rev. Lett.}\ }\textbf {\bibinfo {volume} {120}},\
  \bibinfo {pages} {210601} (\bibinfo {year} {2018})}\BibitemShut {NoStop}%
\bibitem [{\citenamefont {Ajisaka}\ and\ \citenamefont
  {Barra}(2013)}]{Ajisaka2013}%
  \BibitemOpen
  \bibfield  {author} {\bibinfo {author} {\bibfnamefont {S.}~\bibnamefont
  {Ajisaka}}\ and\ \bibinfo {author} {\bibfnamefont {F.}~\bibnamefont
  {Barra}},\ }\bibfield  {title} {\bibinfo {title} {Nonequilibrium mesoscopic
  fermi-reservoir distribution and particle current through a coherent quantum
  system},\ }\href {https://doi.org/10.1103/PhysRevB.87.195114} {\bibfield
  {journal} {\bibinfo  {journal} {Phys. Rev. B}\ }\textbf {\bibinfo {volume}
  {87}},\ \bibinfo {pages} {195114} (\bibinfo {year} {2013})}\BibitemShut
  {NoStop}%
\bibitem [{\citenamefont {Schaller}\ \emph {et~al.}(2014)\citenamefont
  {Schaller}, \citenamefont {Nietner},\ and\ \citenamefont
  {Brandes}}]{Schaller2014}%
  \BibitemOpen
  \bibfield  {author} {\bibinfo {author} {\bibfnamefont {G.}~\bibnamefont
  {Schaller}}, \bibinfo {author} {\bibfnamefont {C.}~\bibnamefont {Nietner}},\
  and\ \bibinfo {author} {\bibfnamefont {T.}~\bibnamefont {Brandes}},\
  }\bibfield  {title} {\bibinfo {title} {Relaxation dynamics of
  meso-reservoirs},\ }\href {https://doi.org/10.1088/1367-2630/16/12/125011}
  {\bibfield  {journal} {\bibinfo  {journal} {New J. Phys.}\ }\textbf {\bibinfo
  {volume} {16}},\ \bibinfo {pages} {125011} (\bibinfo {year}
  {2014})}\BibitemShut {NoStop}%
\bibitem [{\citenamefont {Reeb}\ and\ \citenamefont
  {Wolf}(2014)}]{ReebWolf2014}%
  \BibitemOpen
  \bibfield  {author} {\bibinfo {author} {\bibfnamefont {D.}~\bibnamefont
  {Reeb}}\ and\ \bibinfo {author} {\bibfnamefont {M.~M.}\ \bibnamefont
  {Wolf}},\ }\bibfield  {title} {\bibinfo {title} {An improved landauer
  principle with finite-size corrections},\ }\href
  {https://doi.org/10.1088/1367-2630/16/10/103011} {\bibfield  {journal}
  {\bibinfo  {journal} {New J. Phys.}\ }\textbf {\bibinfo {volume} {16}},\
  \bibinfo {pages} {103011} (\bibinfo {year} {2014})}\BibitemShut {NoStop}%
\bibitem [{\citenamefont {Amato}\ \emph {et~al.}(2020)\citenamefont {Amato},
  \citenamefont {Breuer}, \citenamefont {Wimberger}, \citenamefont
  {Rodr{\'i}guez},\ and\ \citenamefont {Buchleitner}}]{Amato2020}%
  \BibitemOpen
  \bibfield  {author} {\bibinfo {author} {\bibfnamefont {G.}~\bibnamefont
  {Amato}}, \bibinfo {author} {\bibfnamefont {H.-P.}\ \bibnamefont {Breuer}},
  \bibinfo {author} {\bibfnamefont {S.}~\bibnamefont {Wimberger}}, \bibinfo
  {author} {\bibfnamefont {A.}~\bibnamefont {Rodr{\'i}guez}},\ and\ \bibinfo
  {author} {\bibfnamefont {A.}~\bibnamefont {Buchleitner}},\ }\bibfield
  {title} {\bibinfo {title} {Noninteracting many-particle quantum transport
  between finite reservoirs},\ }\href
  {https://doi.org/10.1103/PhysRevA.102.022207} {\bibfield  {journal} {\bibinfo
   {journal} {Phys. Rev. A}\ }\textbf {\bibinfo {volume} {102}},\ \bibinfo
  {pages} {022207} (\bibinfo {year} {2020})}\BibitemShut {NoStop}%
\bibitem [{\citenamefont {Riera-Campeny}\ \emph {et~al.}(2021)\citenamefont
  {Riera-Campeny}, \citenamefont {Sanpera},\ and\ \citenamefont
  {Strasberg}}]{RieraCampeny2021}%
  \BibitemOpen
  \bibfield  {author} {\bibinfo {author} {\bibfnamefont {A.}~\bibnamefont
  {Riera-Campeny}}, \bibinfo {author} {\bibfnamefont {A.}~\bibnamefont
  {Sanpera}},\ and\ \bibinfo {author} {\bibfnamefont {P.}~\bibnamefont
  {Strasberg}},\ }\bibfield  {title} {\bibinfo {title} {Quantum systems
  correlated with a finite bath: Nonequilibrium dynamics and thermodynamics},\
  }\href {https://doi.org/10.1103/PRXQuantum.2.010340} {\bibfield  {journal}
  {\bibinfo  {journal} {PRX Quantum}\ }\textbf {\bibinfo {volume} {2}},\
  \bibinfo {pages} {010340} (\bibinfo {year} {2021})}\BibitemShut {NoStop}%
\bibitem [{\citenamefont {Lobejko}(2021)}]{Lobejko2021}%
  \BibitemOpen
  \bibfield  {author} {\bibinfo {author} {\bibfnamefont {M.}~\bibnamefont
  {Lobejko}},\ }\bibfield  {title} {\bibinfo {title} {The tight second law
  inequality for coherent quantum systems and finite-size heat baths},\ }\href
  {https://doi.org/10.1038/s41467-021-21140-4} {\bibfield  {journal} {\bibinfo
  {journal} {Nat. Commun.}\ }\textbf {\bibinfo {volume} {12}},\ \bibinfo
  {pages} {918} (\bibinfo {year} {2021})}\BibitemShut {NoStop}%
\bibitem [{\citenamefont {Strasberg}\ \emph {et~al.}(2021)\citenamefont
  {Strasberg}, \citenamefont {Garcia~Diaz},\ and\ \citenamefont
  {Riera-Campeny}}]{Strasberg2021}%
  \BibitemOpen
  \bibfield  {author} {\bibinfo {author} {\bibfnamefont {P.}~\bibnamefont
  {Strasberg}}, \bibinfo {author} {\bibfnamefont {M.}~\bibnamefont
  {Garcia~Diaz}},\ and\ \bibinfo {author} {\bibfnamefont {A.}~\bibnamefont
  {Riera-Campeny}},\ }\bibfield  {title} {\bibinfo {title} {Clausius inequality
  for finite baths reveals universal efficiency improvements},\ }\href
  {https://doi.org/10.1103/PhysRevE.104.L022103} {\bibfield  {journal}
  {\bibinfo  {journal} {Phys. Rev. E}\ }\textbf {\bibinfo {volume} {104}},\
  \bibinfo {pages} {L022103} (\bibinfo {year} {2021})}\BibitemShut {NoStop}%
\bibitem [{\citenamefont {de~los Santos}\ and\ \citenamefont
  {Lopez-Lacomba}(2013)}]{deLosSantos2013}%
  \BibitemOpen
  \bibfield  {author} {\bibinfo {author} {\bibfnamefont {F.}~\bibnamefont
  {de~los Santos}}\ and\ \bibinfo {author} {\bibfnamefont {A.}~\bibnamefont
  {Lopez-Lacomba}},\ }\bibfield  {title} {\bibinfo {title} {A note on heat
  reservoirs and the like},\ }\href
  {https://doi.org/10.1088/0143-0807/34/3/659} {\bibfield  {journal} {\bibinfo
  {journal} {Eur. J. Phys.}\ }\textbf {\bibinfo {volume} {34}},\ \bibinfo
  {pages} {659} (\bibinfo {year} {2013})}\BibitemShut {NoStop}%
\bibitem [{\citenamefont {Schnell}\ \emph {et~al.}(2012)\citenamefont
  {Schnell}, \citenamefont {Vlugt}, \citenamefont {Simon}, \citenamefont
  {Bedeaux},\ and\ \citenamefont {Kjelstrup}}]{Schnell2012}%
  \BibitemOpen
  \bibfield  {author} {\bibinfo {author} {\bibfnamefont {S.~K.}\ \bibnamefont
  {Schnell}}, \bibinfo {author} {\bibfnamefont {T.~J.~H.}\ \bibnamefont
  {Vlugt}}, \bibinfo {author} {\bibfnamefont {J.-M.}\ \bibnamefont {Simon}},
  \bibinfo {author} {\bibfnamefont {D.}~\bibnamefont {Bedeaux}},\ and\ \bibinfo
  {author} {\bibfnamefont {S.}~\bibnamefont {Kjelstrup}},\ }\bibfield  {title}
  {\bibinfo {title} {Thermodynamics of small systems embedded in a reservoir: a
  detailed analysis of finite size effects},\ }\href
  {https://doi.org/10.1080/00268976.2011.637524} {\bibfield  {journal}
  {\bibinfo  {journal} {Mol. Phys.}\ }\textbf {\bibinfo {volume} {110}},\
  \bibinfo {pages} {1069} (\bibinfo {year} {2012})}\BibitemShut {NoStop}%
\bibitem [{\citenamefont {van~den Berg}\ \emph {et~al.}(2015)\citenamefont
  {van~den Berg}, \citenamefont {Brange},\ and\ \citenamefont
  {Samuelsson}}]{vanDenBerg2015}%
  \BibitemOpen
  \bibfield  {author} {\bibinfo {author} {\bibfnamefont {T.~L.}\ \bibnamefont
  {van~den Berg}}, \bibinfo {author} {\bibfnamefont {F.}~\bibnamefont
  {Brange}},\ and\ \bibinfo {author} {\bibfnamefont {P.}~\bibnamefont
  {Samuelsson}},\ }\bibfield  {title} {\bibinfo {title} {Energy and temperature
  fluctuations in the single electron box},\ }\href
  {https://doi.org/10.1088/1367-2630/17/7/075012} {\bibfield  {journal}
  {\bibinfo  {journal} {New J. Phys.}\ }\textbf {\bibinfo {volume} {17}},\
  \bibinfo {pages} {075012} (\bibinfo {year} {2015})}\BibitemShut {NoStop}%
\bibitem [{\citenamefont {Suomela}\ \emph {et~al.}(2016)\citenamefont
  {Suomela}, \citenamefont {Kutvonen},\ and\ \citenamefont
  {Ala-Nissila}}]{Suomela2016}%
  \BibitemOpen
  \bibfield  {author} {\bibinfo {author} {\bibfnamefont {S.}~\bibnamefont
  {Suomela}}, \bibinfo {author} {\bibfnamefont {A.}~\bibnamefont {Kutvonen}},\
  and\ \bibinfo {author} {\bibfnamefont {T.}~\bibnamefont {Ala-Nissila}},\
  }\bibfield  {title} {\bibinfo {title} {Quantum jump model for a system with a
  finite-size environment},\ }\href
  {https://doi.org/10.1103/PhysRevE.93.062106} {\bibfield  {journal} {\bibinfo
  {journal} {Phys. Rev. E}\ }\textbf {\bibinfo {volume} {93}},\ \bibinfo
  {pages} {062106} (\bibinfo {year} {2016})}\BibitemShut {NoStop}%
\bibitem [{\citenamefont {Davis}(2022)}]{Davis2022}%
  \BibitemOpen
  \bibfield  {author} {\bibinfo {author} {\bibfnamefont {S.}~\bibnamefont
  {Davis}},\ }\bibfield  {title} {\bibinfo {title} {Fluctuating temperature
  outside superstatistics: Thermodynamics of small systems},\ }\href
  {https://doi.org/10.1016/j.physa.2021.126665} {\bibfield  {journal} {\bibinfo
   {journal} {Physica A}\ }\textbf {\bibinfo {volume} {589}},\ \bibinfo {pages}
  {126665} (\bibinfo {year} {2022})}\BibitemShut {NoStop}%
\bibitem [{\citenamefont {Fei}\ and\ \citenamefont {Ma}(2024)}]{FeiMa2024}%
  \BibitemOpen
  \bibfield  {author} {\bibinfo {author} {\bibfnamefont {Z.}~\bibnamefont
  {Fei}}\ and\ \bibinfo {author} {\bibfnamefont {Y.-H.}\ \bibnamefont {Ma}},\
  }\bibfield  {title} {\bibinfo {title} {Temperature fluctuations in mesoscopic
  systems},\ }\href {https://doi.org/10.1103/PhysRevE.109.044101} {\bibfield
  {journal} {\bibinfo  {journal} {Phys. Rev. E}\ }\textbf {\bibinfo {volume}
  {109}},\ \bibinfo {pages} {044101} (\bibinfo {year} {2024})}\BibitemShut
  {NoStop}%
\bibitem [{\citenamefont {Ondrechen}\ \emph {et~al.}(1981)\citenamefont
  {Ondrechen}, \citenamefont {Andresen}, \citenamefont {Mozurkewich},\ and\
  \citenamefont {Berry}}]{Ondrechen1981}%
  \BibitemOpen
  \bibfield  {author} {\bibinfo {author} {\bibfnamefont {M.~J.}\ \bibnamefont
  {Ondrechen}}, \bibinfo {author} {\bibfnamefont {B.}~\bibnamefont {Andresen}},
  \bibinfo {author} {\bibfnamefont {M.}~\bibnamefont {Mozurkewich}},\ and\
  \bibinfo {author} {\bibfnamefont {R.~S.}\ \bibnamefont {Berry}},\ }\bibfield
  {title} {\bibinfo {title} {Maximum work from a finite reservoir by sequential
  carnot cycles},\ }\href {https://doi.org/10.1119/1.12426} {\bibfield
  {journal} {\bibinfo  {journal} {Am. J. Phys.}\ }\textbf {\bibinfo {volume}
  {49}},\ \bibinfo {pages} {681} (\bibinfo {year} {1981})}\BibitemShut
  {NoStop}%
\bibitem [{\citenamefont {Izumida}\ and\ \citenamefont
  {Okuda}(2014)}]{Izumida2014}%
  \BibitemOpen
  \bibfield  {author} {\bibinfo {author} {\bibfnamefont {Y.}~\bibnamefont
  {Izumida}}\ and\ \bibinfo {author} {\bibfnamefont {K.}~\bibnamefont
  {Okuda}},\ }\bibfield  {title} {\bibinfo {title} {Work output and efficiency
  at maximum power of linear irreversible heat engines operating with a
  finite-sized heat source},\ }\href
  {https://doi.org/10.1103/PhysRevLett.112.180603} {\bibfield  {journal}
  {\bibinfo  {journal} {Phys. Rev. Lett.}\ }\textbf {\bibinfo {volume} {112}},\
  \bibinfo {pages} {180603} (\bibinfo {year} {2014})}\BibitemShut {NoStop}%
\bibitem [{\citenamefont {Wang}(2014)}]{Wang2014}%
  \BibitemOpen
  \bibfield  {author} {\bibinfo {author} {\bibfnamefont {Y.}~\bibnamefont
  {Wang}},\ }\bibfield  {title} {\bibinfo {title} {Optimization in
  finite-reservoir finite-time thermodynamics},\ }\href
  {https://doi.org/10.1103/PhysRevE.90.062140} {\bibfield  {journal} {\bibinfo
  {journal} {Phys. Rev. E}\ }\textbf {\bibinfo {volume} {90}},\ \bibinfo
  {pages} {062140} (\bibinfo {year} {2014})}\BibitemShut {NoStop}%
\bibitem [{\citenamefont {Ma}(2020)}]{Ma2020}%
  \BibitemOpen
  \bibfield  {author} {\bibinfo {author} {\bibfnamefont {Y.-H.}\ \bibnamefont
  {Ma}},\ }\bibfield  {title} {\bibinfo {title} {Effect of finite-size heat
  source's heat capacity on the efficiency of heat engine},\ }\href
  {https://doi.org/10.3390/e22091002} {\bibfield  {journal} {\bibinfo
  {journal} {Entropy}\ }\textbf {\bibinfo {volume} {22}},\ \bibinfo {pages}
  {1002} (\bibinfo {year} {2020})}\BibitemShut {NoStop}%
\bibitem [{\citenamefont {Knight}(2024)}]{Knight2024}%
  \BibitemOpen
  \bibfield  {author} {\bibinfo {author} {\bibfnamefont {R.~D.}\ \bibnamefont
  {Knight}},\ }\bibfield  {title} {\bibinfo {title} {Heat engines with finite
  reservoirs},\ }\href {https://doi.org/10.1119/5.0220126} {\bibfield
  {journal} {\bibinfo  {journal} {Am. J. Phys.}\ }\textbf {\bibinfo {volume}
  {92}},\ \bibinfo {pages} {759} (\bibinfo {year} {2024})}\BibitemShut
  {NoStop}%
\bibitem [{\citenamefont {Mamede}\ \emph {et~al.}(2026)\citenamefont {Mamede},
  \citenamefont {Moreira}, \citenamefont {Mitchison},\ and\ \citenamefont
  {Fiore}}]{Mamede2026}%
  \BibitemOpen
  \bibfield  {author} {\bibinfo {author} {\bibfnamefont {I.~N.}\ \bibnamefont
  {Mamede}}, \bibinfo {author} {\bibfnamefont {S.~V.}\ \bibnamefont {Moreira}},
  \bibinfo {author} {\bibfnamefont {M.~T.}\ \bibnamefont {Mitchison}},\ and\
  \bibinfo {author} {\bibfnamefont {C.~E.}\ \bibnamefont {Fiore}},\ }\bibfield
  {title} {\bibinfo {title} {Steady-state heat engines driven by finite
  reservoirs},\ }\href {https://doi.org/10.1103/hwj9-q7hf} {\bibfield
  {journal} {\bibinfo  {journal} {Phys. Rev. E}\ }\textbf {\bibinfo {volume}
  {113}},\ \bibinfo {pages} {014115} (\bibinfo {year} {2026})}\BibitemShut
  {NoStop}%
\bibitem [{\citenamefont {Bera}\ \emph {et~al.}(2022)\citenamefont {Bera},
  \citenamefont {Juli{\`a}-Farr{\'e}}, \citenamefont {Lewenstein},\ and\
  \citenamefont {Bera}}]{Bera2021}%
  \BibitemOpen
  \bibfield  {author} {\bibinfo {author} {\bibfnamefont {M.~L.}\ \bibnamefont
  {Bera}}, \bibinfo {author} {\bibfnamefont {S.}~\bibnamefont
  {Juli{\`a}-Farr{\'e}}}, \bibinfo {author} {\bibfnamefont {M.}~\bibnamefont
  {Lewenstein}},\ and\ \bibinfo {author} {\bibfnamefont {M.~N.}\ \bibnamefont
  {Bera}},\ }\bibfield  {title} {\bibinfo {title} {Quantum heat engines with
  carnot efficiency at maximum power},\ }\href
  {https://doi.org/10.1103/PhysRevResearch.4.013157} {\bibfield  {journal}
  {\bibinfo  {journal} {Phys. Rev. Research}\ }\textbf {\bibinfo {volume}
  {4}},\ \bibinfo {pages} {013157} (\bibinfo {year} {2022})}\BibitemShut
  {NoStop}%
\bibitem [{\citenamefont {Pozas-Kerstjens}\ \emph {et~al.}(2018)\citenamefont
  {Pozas-Kerstjens}, \citenamefont {Brown},\ and\ \citenamefont
  {Hovhannisyan}}]{PozasKerstjens2018}%
  \BibitemOpen
  \bibfield  {author} {\bibinfo {author} {\bibfnamefont {A.}~\bibnamefont
  {Pozas-Kerstjens}}, \bibinfo {author} {\bibfnamefont {P.}~\bibnamefont
  {Brown}},\ and\ \bibinfo {author} {\bibfnamefont {K.~V.}\ \bibnamefont
  {Hovhannisyan}},\ }\bibfield  {title} {\bibinfo {title} {A quantum otto
  engine with finite heat baths: energy, correlations, and degradation},\
  }\href {https://doi.org/10.1088/1367-2630/aaba02} {\bibfield  {journal}
  {\bibinfo  {journal} {New J. Phys.}\ }\textbf {\bibinfo {volume} {20}},\
  \bibinfo {pages} {043034} (\bibinfo {year} {2018})}\BibitemShut {NoStop}%
\bibitem [{\citenamefont {Contreras-Vergara}\ \emph {et~al.}(2023)\citenamefont
  {Contreras-Vergara}, \citenamefont {Sanchez-Salas}, \citenamefont
  {Valencia-Ortega},\ and\ \citenamefont
  {Jimenez-Aquino}}]{ContrerasVergara2023}%
  \BibitemOpen
  \bibfield  {author} {\bibinfo {author} {\bibfnamefont {O.}~\bibnamefont
  {Contreras-Vergara}}, \bibinfo {author} {\bibfnamefont {N.}~\bibnamefont
  {Sanchez-Salas}}, \bibinfo {author} {\bibfnamefont {G.}~\bibnamefont
  {Valencia-Ortega}},\ and\ \bibinfo {author} {\bibfnamefont {J.~I.}\
  \bibnamefont {Jimenez-Aquino}},\ }\bibfield  {title} {\bibinfo {title}
  {Carnot, stirling, and ericsson stochastic heat engines: Efficiency at
  maximum power},\ }\href {https://doi.org/10.1103/PhysRevE.108.014123}
  {\bibfield  {journal} {\bibinfo  {journal} {Phys. Rev. E}\ }\textbf {\bibinfo
  {volume} {108}},\ \bibinfo {pages} {014123} (\bibinfo {year}
  {2023})}\BibitemShut {NoStop}%
\bibitem [{\citenamefont {Xiao}\ \emph {et~al.}(2023)\citenamefont {Xiao},
  \citenamefont {Liu}, \citenamefont {He}, \citenamefont {Zhuang},
  \citenamefont {Liu}, \citenamefont {Yan},\ and\ \citenamefont
  {Wang}}]{Xiao2023}%
  \BibitemOpen
  \bibfield  {author} {\bibinfo {author} {\bibfnamefont {Y.}~\bibnamefont
  {Xiao}}, \bibinfo {author} {\bibfnamefont {D.}~\bibnamefont {Liu}}, \bibinfo
  {author} {\bibfnamefont {J.}~\bibnamefont {He}}, \bibinfo {author}
  {\bibfnamefont {L.}~\bibnamefont {Zhuang}}, \bibinfo {author} {\bibfnamefont
  {W.-M.}\ \bibnamefont {Liu}}, \bibinfo {author} {\bibfnamefont {L.-L.}\
  \bibnamefont {Yan}},\ and\ \bibinfo {author} {\bibfnamefont {J.}~\bibnamefont
  {Wang}},\ }\bibfield  {title} {\bibinfo {title} {Thermodynamics and
  fluctuations in finite-time quantum heat engines under reservoir squeezing},\
  }\href {https://doi.org/10.1103/PhysRevResearch.5.043185} {\bibfield
  {journal} {\bibinfo  {journal} {Phys. Rev. Research}\ }\textbf {\bibinfo
  {volume} {5}},\ \bibinfo {pages} {043185} (\bibinfo {year}
  {2023})}\BibitemShut {NoStop}%
\bibitem [{\citenamefont {Simon}\ \emph {et~al.}(2006)\citenamefont {Simon},
  \citenamefont {Salomez},\ and\ \citenamefont {Feinberg}}]{Simon2006}%
  \BibitemOpen
  \bibfield  {author} {\bibinfo {author} {\bibfnamefont {P.}~\bibnamefont
  {Simon}}, \bibinfo {author} {\bibfnamefont {J.}~\bibnamefont {Salomez}},\
  and\ \bibinfo {author} {\bibfnamefont {D.}~\bibnamefont {Feinberg}},\
  }\bibfield  {title} {\bibinfo {title} {Transport spectroscopy of a kondo
  quantum dot coupled to a finite size grain},\ }\href
  {https://doi.org/10.1103/PhysRevB.73.205325} {\bibfield  {journal} {\bibinfo
  {journal} {Phys. Rev. B}\ }\textbf {\bibinfo {volume} {73}},\ \bibinfo
  {pages} {205325} (\bibinfo {year} {2006})}\BibitemShut {NoStop}%
\bibitem [{\citenamefont {Ro{\ss}nagel}\ \emph {et~al.}(2016)\citenamefont
  {Ro{\ss}nagel}, \citenamefont {Dawkins}, \citenamefont {Tolazzi},
  \citenamefont {Abah}, \citenamefont {Lutz}, \citenamefont {Schmidt-Kaler},\
  and\ \citenamefont {Singer}}]{Johannes2016}%
  \BibitemOpen
  \bibfield  {author} {\bibinfo {author} {\bibfnamefont {J.}~\bibnamefont
  {Ro{\ss}nagel}}, \bibinfo {author} {\bibfnamefont {S.~T.}\ \bibnamefont
  {Dawkins}}, \bibinfo {author} {\bibfnamefont {K.~N.}\ \bibnamefont
  {Tolazzi}}, \bibinfo {author} {\bibfnamefont {O.}~\bibnamefont {Abah}},
  \bibinfo {author} {\bibfnamefont {E.}~\bibnamefont {Lutz}}, \bibinfo {author}
  {\bibfnamefont {F.}~\bibnamefont {Schmidt-Kaler}},\ and\ \bibinfo {author}
  {\bibfnamefont {K.}~\bibnamefont {Singer}},\ }\bibfield  {title} {\bibinfo
  {title} {A single-atom heat engine},\ }\href
  {https://doi.org/10.1126/science.aad6320} {\bibfield  {journal} {\bibinfo
  {journal} {Science}\ }\textbf {\bibinfo {volume} {352}},\ \bibinfo {pages}
  {325} (\bibinfo {year} {2016})}\BibitemShut {NoStop}%
\bibitem [{\citenamefont {Moreira}\ \emph {et~al.}(2023)\citenamefont
  {Moreira}, \citenamefont {Samuelsson},\ and\ \citenamefont
  {Potts}}]{Moreira2023}%
  \BibitemOpen
  \bibfield  {author} {\bibinfo {author} {\bibfnamefont {S.~V.}\ \bibnamefont
  {Moreira}}, \bibinfo {author} {\bibfnamefont {P.}~\bibnamefont
  {Samuelsson}},\ and\ \bibinfo {author} {\bibfnamefont {P.~P.}\ \bibnamefont
  {Potts}},\ }\bibfield  {title} {\bibinfo {title} {Stochastic thermodynamics
  of a quantum dot coupled to a finite-size reservoir},\ }\href
  {https://doi.org/10.1103/PhysRevLett.131.220405} {\bibfield  {journal}
  {\bibinfo  {journal} {Phys. Rev. Lett.}\ }\textbf {\bibinfo {volume} {131}},\
  \bibinfo {pages} {220405} (\bibinfo {year} {2023})}\BibitemShut {NoStop}%
\bibitem [{\citenamefont {Matern}\ \emph {et~al.}(2024)\citenamefont {Matern},
  \citenamefont {Moreira}, \citenamefont {Samuelsson},\ and\ \citenamefont
  {Leijnse}}]{Matern2024}%
  \BibitemOpen
  \bibfield  {author} {\bibinfo {author} {\bibfnamefont {S.}~\bibnamefont
  {Matern}}, \bibinfo {author} {\bibfnamefont {S.~V.}\ \bibnamefont {Moreira}},
  \bibinfo {author} {\bibfnamefont {P.}~\bibnamefont {Samuelsson}},\ and\
  \bibinfo {author} {\bibfnamefont {M.}~\bibnamefont {Leijnse}},\ }\bibfield
  {title} {\bibinfo {title} {Thermoelectric cooling of a finite reservoir
  coupled to a quantum dot},\ }\href
  {https://doi.org/10.1103/PhysRevB.110.205423} {\bibfield  {journal} {\bibinfo
   {journal} {Phys. Rev. B}\ }\textbf {\bibinfo {volume} {110}},\ \bibinfo
  {pages} {205423} (\bibinfo {year} {2024})}\BibitemShut {NoStop}%
\bibitem [{\citenamefont {So}\ \emph {et~al.}(2026)\citenamefont {So},
  \citenamefont {Zhu}, \citenamefont {Suganthi}, \citenamefont {Menon},
  \citenamefont {Tomaras}, \citenamefont {Zhuravel}, \citenamefont {Pu},\ and\
  \citenamefont {Pagano}}]{So2026}%
  \BibitemOpen
  \bibfield  {author} {\bibinfo {author} {\bibfnamefont {V.}~\bibnamefont
  {So}}, \bibinfo {author} {\bibfnamefont {M.}~\bibnamefont {Zhu}}, \bibinfo
  {author} {\bibfnamefont {M.~D.}\ \bibnamefont {Suganthi}}, \bibinfo {author}
  {\bibfnamefont {A.}~\bibnamefont {Menon}}, \bibinfo {author} {\bibfnamefont
  {G.}~\bibnamefont {Tomaras}}, \bibinfo {author} {\bibfnamefont
  {R.}~\bibnamefont {Zhuravel}}, \bibinfo {author} {\bibfnamefont
  {H.}~\bibnamefont {Pu}},\ and\ \bibinfo {author} {\bibfnamefont
  {G.}~\bibnamefont {Pagano}},\ }\bibfield  {title} {\bibinfo {title}
  {Experimental realization of thermal reservoirs with tunable temperature in a
  trapped-ion spin-boson simulator},\ }\href
  {https://doi.org/10.1103/mf8d-91ws} {\bibfield  {journal} {\bibinfo
  {journal} {Phys. Rev. Lett.}\ }\textbf {\bibinfo {volume} {137}},\ \bibinfo
  {pages} {050604} (\bibinfo {year} {2026})}\BibitemShut {NoStop}%
\bibitem [{\citenamefont {Gallego-Marcos}\ \emph {et~al.}(2014)\citenamefont
  {Gallego-Marcos}, \citenamefont {Platero}, \citenamefont {Nietner},
  \citenamefont {Schaller},\ and\ \citenamefont {Brandes}}]{GallegoMarcos2014}%
  \BibitemOpen
  \bibfield  {author} {\bibinfo {author} {\bibfnamefont {F.}~\bibnamefont
  {Gallego-Marcos}}, \bibinfo {author} {\bibfnamefont {G.}~\bibnamefont
  {Platero}}, \bibinfo {author} {\bibfnamefont {C.}~\bibnamefont {Nietner}},
  \bibinfo {author} {\bibfnamefont {G.}~\bibnamefont {Schaller}},\ and\
  \bibinfo {author} {\bibfnamefont {T.}~\bibnamefont {Brandes}},\ }\bibfield
  {title} {\bibinfo {title} {Nonequilibrium relaxation transport of ultracold
  atoms},\ }\href {https://doi.org/10.1103/PhysRevA.90.033614} {\bibfield
  {journal} {\bibinfo  {journal} {Phys. Rev. A}\ }\textbf {\bibinfo {volume}
  {90}},\ \bibinfo {pages} {033614} (\bibinfo {year} {2014})}\BibitemShut
  {NoStop}%
\bibitem [{\citenamefont {Quan}\ \emph {et~al.}(2007)\citenamefont {Quan},
  \citenamefont {Liu}, \citenamefont {Sun},\ and\ \citenamefont
  {Nori}}]{Quan2007}%
  \BibitemOpen
  \bibfield  {author} {\bibinfo {author} {\bibfnamefont {H.~T.}\ \bibnamefont
  {Quan}}, \bibinfo {author} {\bibfnamefont {Y.-x.}\ \bibnamefont {Liu}},
  \bibinfo {author} {\bibfnamefont {C.~P.}\ \bibnamefont {Sun}},\ and\ \bibinfo
  {author} {\bibfnamefont {F.}~\bibnamefont {Nori}},\ }\bibfield  {title}
  {\bibinfo {title} {Quantum thermodynamic cycles and quantum heat engines},\
  }\href {https://doi.org/10.1103/PhysRevE.76.031105} {\bibfield  {journal}
  {\bibinfo  {journal} {Phys. Rev. E}\ }\textbf {\bibinfo {volume} {76}},\
  \bibinfo {pages} {031105} (\bibinfo {year} {2007})}\BibitemShut {NoStop}%
\bibitem [{\citenamefont {Koski}\ \emph {et~al.}(2014)\citenamefont {Koski},
  \citenamefont {Maisi}, \citenamefont {Sagawa},\ and\ \citenamefont
  {Pekola}}]{Koski2014}%
  \BibitemOpen
  \bibfield  {author} {\bibinfo {author} {\bibfnamefont {J.~V.}\ \bibnamefont
  {Koski}}, \bibinfo {author} {\bibfnamefont {V.~F.}\ \bibnamefont {Maisi}},
  \bibinfo {author} {\bibfnamefont {T.}~\bibnamefont {Sagawa}},\ and\ \bibinfo
  {author} {\bibfnamefont {J.~P.}\ \bibnamefont {Pekola}},\ }\bibfield  {title}
  {\bibinfo {title} {Experimental realization of a szilard engine with a single
  electron},\ }\href {https://doi.org/10.1073/pnas.1406966111} {\bibfield
  {journal} {\bibinfo  {journal} {Proc. Natl. Acad. Sci. U.S.A.}\ }\textbf
  {\bibinfo {volume} {111}},\ \bibinfo {pages} {13786} (\bibinfo {year}
  {2014})}\BibitemShut {NoStop}%
\bibitem [{\citenamefont {Champain}\ \emph {et~al.}(2024)\citenamefont
  {Champain}, \citenamefont {Schmitt}, \citenamefont {Bertrand}, \citenamefont
  {Niebojewski}, \citenamefont {Maurand}, \citenamefont {Jehl}, \citenamefont
  {Winkelmann}, \citenamefont {De~Franceschi},\ and\ \citenamefont
  {Brun}}]{Champain2024}%
  \BibitemOpen
  \bibfield  {author} {\bibinfo {author} {\bibfnamefont {V.}~\bibnamefont
  {Champain}}, \bibinfo {author} {\bibfnamefont {V.}~\bibnamefont {Schmitt}},
  \bibinfo {author} {\bibfnamefont {B.}~\bibnamefont {Bertrand}}, \bibinfo
  {author} {\bibfnamefont {H.}~\bibnamefont {Niebojewski}}, \bibinfo {author}
  {\bibfnamefont {R.}~\bibnamefont {Maurand}}, \bibinfo {author} {\bibfnamefont
  {X.}~\bibnamefont {Jehl}}, \bibinfo {author} {\bibfnamefont {C.}~\bibnamefont
  {Winkelmann}}, \bibinfo {author} {\bibfnamefont {S.}~\bibnamefont
  {De~Franceschi}},\ and\ \bibinfo {author} {\bibfnamefont {B.}~\bibnamefont
  {Brun}},\ }\bibfield  {title} {\bibinfo {title} {Real-time millikelvin
  thermometry in a semiconductor-qubit architecture},\ }\href
  {https://doi.org/10.1103/PhysRevApplied.21.064039} {\bibfield  {journal}
  {\bibinfo  {journal} {Phys. Rev. Applied}\ }\textbf {\bibinfo {volume}
  {21}},\ \bibinfo {pages} {064039} (\bibinfo {year} {2024})}\BibitemShut
  {NoStop}%
\bibitem [{\citenamefont {Karimi}\ and\ \citenamefont
  {Pekola}(2020)}]{Karimi2020}%
  \BibitemOpen
  \bibfield  {author} {\bibinfo {author} {\bibfnamefont {B.}~\bibnamefont
  {Karimi}}\ and\ \bibinfo {author} {\bibfnamefont {J.~P.}\ \bibnamefont
  {Pekola}},\ }\bibfield  {title} {\bibinfo {title} {Reaching the ultimate
  energy resolution of a quantum detector},\ }\href
  {https://doi.org/10.1038/s41467-019-14247-2} {\bibfield  {journal} {\bibinfo
  {journal} {Nat. Commun.}\ }\textbf {\bibinfo {volume} {11}},\ \bibinfo
  {pages} {367} (\bibinfo {year} {2020})}\BibitemShut {NoStop}%
\bibitem [{\citenamefont {Johal}(2016)}]{Johal2016}%
  \BibitemOpen
  \bibfield  {author} {\bibinfo {author} {\bibfnamefont {R.~S.}\ \bibnamefont
  {Johal}},\ }\bibfield  {title} {\bibinfo {title} {Optimal performance of heat
  engines with a finite source or sink and inequalities between means},\ }\href
  {https://doi.org/10.1103/PhysRevE.94.012123} {\bibfield  {journal} {\bibinfo
  {journal} {Phys. Rev. E}\ }\textbf {\bibinfo {volume} {94}},\ \bibinfo
  {pages} {012123} (\bibinfo {year} {2016})}\BibitemShut {NoStop}%
\bibitem [{\citenamefont {Tajima}\ and\ \citenamefont
  {Hayashi}(2017)}]{Tajima2017}%
  \BibitemOpen
  \bibfield  {author} {\bibinfo {author} {\bibfnamefont {H.}~\bibnamefont
  {Tajima}}\ and\ \bibinfo {author} {\bibfnamefont {M.}~\bibnamefont
  {Hayashi}},\ }\bibfield  {title} {\bibinfo {title} {Finite-size effect on
  optimal efficiency of heat engines},\ }\href
  {https://doi.org/10.1103/PhysRevE.96.012128} {\bibfield  {journal} {\bibinfo
  {journal} {Phys. Rev. E}\ }\textbf {\bibinfo {volume} {96}},\ \bibinfo
  {pages} {012128} (\bibinfo {year} {2017})}\BibitemShut {NoStop}%
\bibitem [{\citenamefont {Richens}\ \emph {et~al.}(2018)\citenamefont
  {Richens}, \citenamefont {Alhambra},\ and\ \citenamefont
  {Masanes}}]{Richens2018}%
  \BibitemOpen
  \bibfield  {author} {\bibinfo {author} {\bibfnamefont {J.~G.}\ \bibnamefont
  {Richens}}, \bibinfo {author} {\bibfnamefont {{\'A}.~M.}\ \bibnamefont
  {Alhambra}},\ and\ \bibinfo {author} {\bibfnamefont {L.}~\bibnamefont
  {Masanes}},\ }\bibfield  {title} {\bibinfo {title} {Finite-bath corrections
  to the second law of thermodynamics},\ }\href
  {https://doi.org/10.1103/PhysRevE.97.062132} {\bibfield  {journal} {\bibinfo
  {journal} {Phys. Rev. E}\ }\textbf {\bibinfo {volume} {97}},\ \bibinfo
  {pages} {062132} (\bibinfo {year} {2018})}\BibitemShut {NoStop}%
\bibitem [{\citenamefont {Mohammady}\ and\ \citenamefont
  {Romito}(2019)}]{Mohammady2019}%
  \BibitemOpen
  \bibfield  {author} {\bibinfo {author} {\bibfnamefont {M.~H.}\ \bibnamefont
  {Mohammady}}\ and\ \bibinfo {author} {\bibfnamefont {A.}~\bibnamefont
  {Romito}},\ }\bibfield  {title} {\bibinfo {title} {Efficiency of a cyclic
  quantum heat engine with finite-size baths},\ }\href
  {https://doi.org/10.1103/PhysRevE.100.012122} {\bibfield  {journal} {\bibinfo
   {journal} {Phys. Rev. E}\ }\textbf {\bibinfo {volume} {100}},\ \bibinfo
  {pages} {012122} (\bibinfo {year} {2019})}\BibitemShut {NoStop}%
\bibitem [{\citenamefont {Yuan}\ \emph {et~al.}(2022)\citenamefont {Yuan},
  \citenamefont {Ma},\ and\ \citenamefont {Sun}}]{Yuan2022}%
  \BibitemOpen
  \bibfield  {author} {\bibinfo {author} {\bibfnamefont {H.}~\bibnamefont
  {Yuan}}, \bibinfo {author} {\bibfnamefont {Y.-H.}\ \bibnamefont {Ma}},\ and\
  \bibinfo {author} {\bibfnamefont {C.~P.}\ \bibnamefont {Sun}},\ }\bibfield
  {title} {\bibinfo {title} {Optimizing thermodynamic cycles with two
  finite-sized reservoirs},\ }\href
  {https://doi.org/10.1103/PhysRevE.105.L022101} {\bibfield  {journal}
  {\bibinfo  {journal} {Phys. Rev. E}\ }\textbf {\bibinfo {volume} {105}},\
  \bibinfo {pages} {L022101} (\bibinfo {year} {2022})}\BibitemShut {NoStop}%
\bibitem [{SM()}]{SM}%
  \BibitemOpen
  \href@noop {} {}\bibinfo {note} {See supplemental material.}\BibitemShut
  {Stop}%
\bibitem [{\citenamefont {Reiter}\ and\ \citenamefont
  {S{\o}rensen}(2012)}]{Reiter2012}%
  \BibitemOpen
  \bibfield  {author} {\bibinfo {author} {\bibfnamefont {F.}~\bibnamefont
  {Reiter}}\ and\ \bibinfo {author} {\bibfnamefont {A.~S.}\ \bibnamefont
  {S{\o}rensen}},\ }\bibfield  {title} {\bibinfo {title} {Effective operator
  formalism for open quantum systems},\ }\href
  {https://doi.org/10.1103/PhysRevA.85.032111} {\bibfield  {journal} {\bibinfo
  {journal} {Phys. Rev. A}\ }\textbf {\bibinfo {volume} {85}},\ \bibinfo
  {pages} {032111} (\bibinfo {year} {2012})}\BibitemShut {NoStop}%
\end{thebibliography}%

\begin{widetext}
\begin{center}
\textbf{End Matter}
\end{center}
\end{widetext}
\textit{Appendix A: Lindblad form of stochastic master equation\textemdash}Ensemble averaging over all the stochastic trajectories, the evolution of probability distribution is given as $\dot{\bm{p}}(t)=\bm{M}(t)\bm{p}(t)$, where the probability distribution $\bm{p}(t)=[p_{g}(t), p_{e}(t)]$ is obtained by $p_{g}(t)=\mathsf{E}[r_g(E_t)]$ and $p_{e}(t)=\mathsf{E}[r_e(E_t-\epsilon_t)]$. In the two-level system, we can rewrite this master equation in the Lindblad form as $\dot{\rho}=\gamma_{g}(\epsilon_t,E_t)\mathcal{D}[\sigma_+]\rho+\gamma_{e}(\epsilon_t, E_t-\epsilon_t) \mathcal{D}[\sigma_-]\rho$ with $\sigma_-=|g\rangle\langle e|$, $\sigma_+=\sigma_{-}^{\dagger}$ and super-operator$\mathcal{D}[o]\rho=o\rho o^{\dagger}-(o^{\dagger}o \rho+\rho o^{\dagger}o)/2$. Thus, the probability distribution relations is obtained as $\dot{p}_g(t)= \mathrm{Tr}[\dot{\rho} \lvert g \rangle \langle g \rvert]$ and $\dot{p}_e(t) = \mathrm{Tr}[\dot{\rho} \lvert e \rangle \langle e \rvert]$. In order to solve the LME, we must ascertain the time-dependent reservoir energy $E_t$ to determine the Fermi distributions $f(\epsilon_t, E_t)$ and $f(\epsilon_t, E_t - \epsilon_t)$. If the temperature of reservoir keeps unchanged, it will give $E_t \gg \epsilon_0$ and the reservoir is infinite.
 
\begin{figure}[htpb]
\centering
\includegraphics[width=0.99\linewidth]{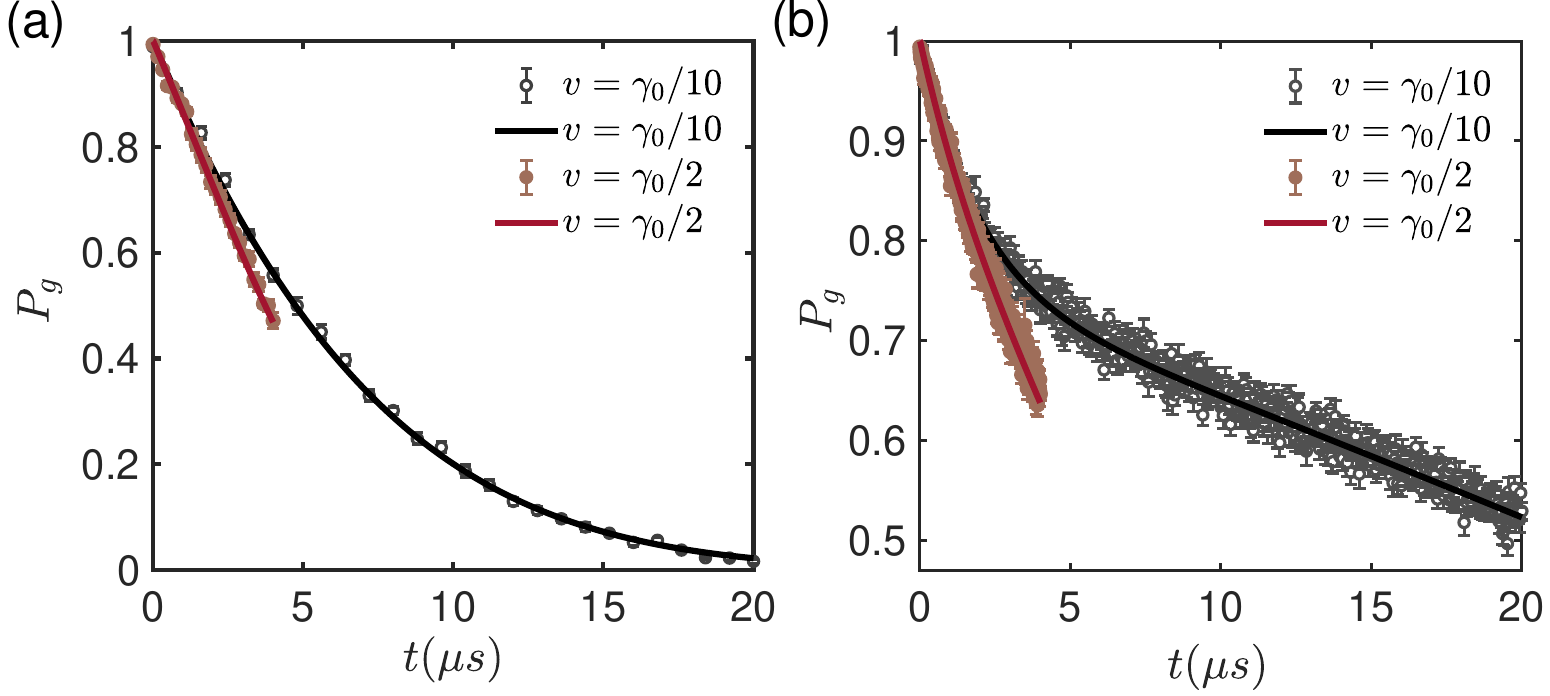}
\caption{ The evolution of population for (a) only the dissipative process of $|e\rangle\rightarrow |g\rangle$ applied and (b) a dual dissipative process $(|g\rangle\rightarrow |e\rangle$ and $|e\rangle\rightarrow |g\rangle)$ applied, respectively, where the time dependent dissipations are controlled as $\gamma_{g}(t) = \gamma_{0} f(\epsilon,E)$ and $\gamma_{e}(t) = \gamma_0 [1 - f(\epsilon, E)]$ with the total dissipative rate $\gamma_0=50~\mathrm{kHz}$ and the energy of two-level system adjusted as $\epsilon_t = \epsilon_0 (1 - vt) $ with $v$ denoting the control speed. The points and curves represent the results of experimental measurement and numerical calculation of LME, respectively. Here the decay rate of excited state is given as $\Gamma/2\pi=22.4$~MHz, total duration $\tau=1/v$, dimensionless representations are used for initial energy difference $\epsilon_{0} = 1$ and constant temperature $T = 1$, and heat reservoir is assumed to have an infinite heat capacity and energy to keep temperature constant.}
 \label{Fig:11}
 \end{figure}  

\textit{Appendix B: Realization of dual dissipative processes\textemdash}As shown in Fig.~\ref{Fig:1}(b), the Hamiltonian of system can be described as $H(t) = [\Omega_{g}(t)\left(|g\rangle \langle p_1|+|p_1\rangle \langle g|\right)+\Omega_{e}(t)(|e\rangle \langle p_2|+|p_2\rangle \langle e|)]/2$ with $\Omega_{g,e}(t)$ denoting the time-dependent Rabi frequency of 397-nm lasers. Then, the dynamics of system is obtained as $\dot{\rho}_{\rm four} = -i[H(t),\rho]+\sum_{k=1}^4\mathcal{D}[L_k]\rho$ with the superoperator $\mathcal{D}[L_k]\rho=L_k\rho L_k^{\dagger}-\{L_k^{\dagger} L_k,\rho\}/2$ and the dissipative operators as [also see the supplementary materials for details]
\begin{equation}
\begin{aligned}
L_1&=&\sqrt{2\Gamma_0}|g\rangle \langle p_1|, L_2=\sqrt{\Gamma_0}|e\rangle \langle p_1|, \\
L_3&=&\sqrt{\Gamma_0}|g\rangle \langle p_2|, L_4=\sqrt{2\Gamma_0}|e\rangle \langle p_2|.
\end{aligned}
\label{S6}
\end{equation}
Then, the effective dissipative rates, obtained by using the effective operator formalism~\cite{Reiter2012},
are given as $\gamma_g(t)=\Omega_0^2(t)/9\Gamma_0$ and $\gamma_e(t)=\Omega_1^2(t)/9\Gamma_0$ with $\Gamma_0=\Gamma/3$ and decay rate of excited state as $\Gamma/2\pi=22.4$~MHz. For the temperature $T_t>0$ and two-level energy $\epsilon_t\geq 0$, the Fermi distribution $f(\epsilon_t,E_t)\leq 0.5$, giving the relation $\gamma_{e}(t)\geq\gamma_{g}(t)$. In the steady state, it satisfies $P_{1}\gamma_{g}=\gamma_{e}P_{2}$, giving $P_{2}/P_{1}=\gamma_{g}/\gamma_{e}=f(\epsilon_t,E_t)/(1-f(\epsilon_t,E_t))\leq 1$. 

In Fig.~\ref{Fig:11}, we experimentally show the real-time evolution of system under the time-dependent dissipative channel, controlled by a linearly modulating energy change, where the dynamics no longer exhibits an exponential decay behaviour. Under a fast dissipative driving, both of them nonadiabatically evolve to a nonequilibrium state, while under a slow dissipative driving, it approximately exponentially decays to the steady state ($P_g^s=0$) for a single dissipative process [see Fig.~\ref{Fig:11}(a)], however, it first shows a fast decay and then nearly linear evolve towards the steady state ($P_g^s=0.5$) for a dual dissipative dynamics [see Fig.~\ref{Fig:11}(b)].

\begin{figure}[hptb]
\centering
\includegraphics[width=0.95\linewidth]{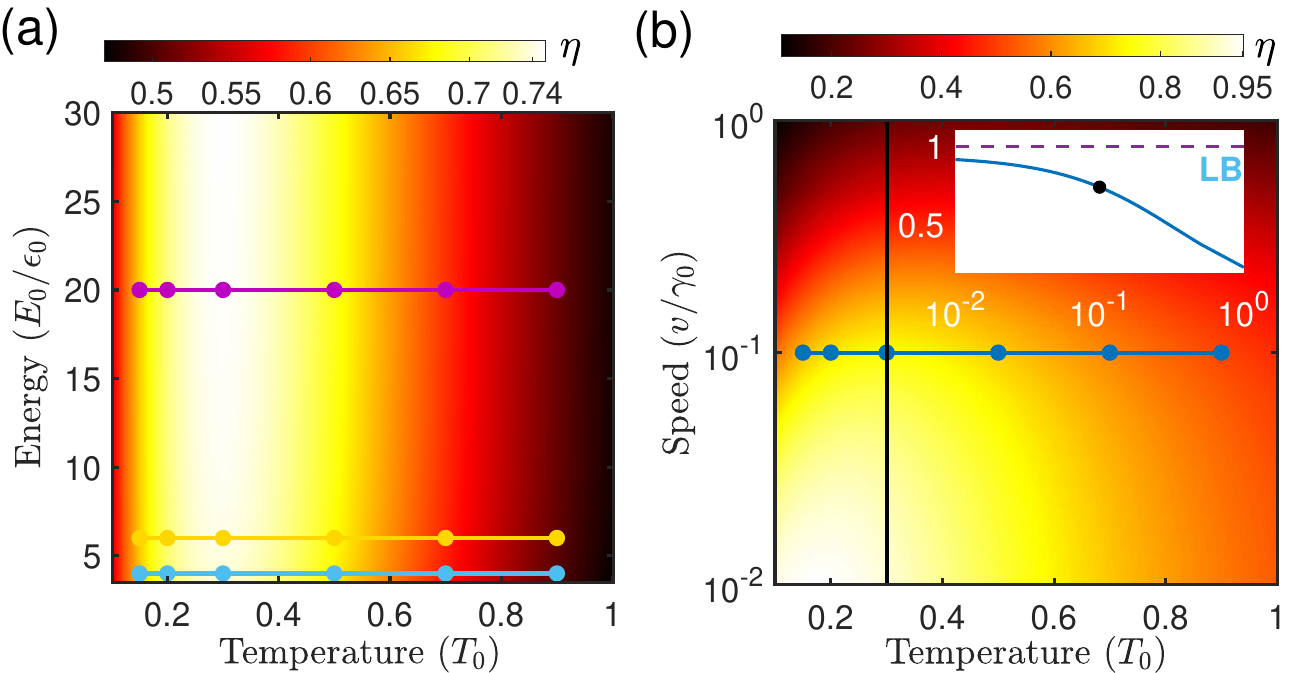}
\caption{(a) The $T_0\leftrightarrow E_0$ phase diagram and (b) the $T_0\leftrightarrow v$ phase diagram of conversion efficiency, where $E_0$ and $v$ are the reservoir's energy and control speed, respectively. The three lines in (a) and blue line in (b) denote the position of selecting parameters in Fig.~\ref{Fig4}, and the inset of (b) show the conversion efficiency vs the control speed along the black line ($T_0=0.3$). Here the parameters are selected as $\epsilon_0 = 1$,  $v = \gamma_0 / 10$ in (a), and $E_0=6\epsilon_0$ in (b). }
\label{Fig4e}
\end{figure}

\textit{Appendix C: Conversion efficiency under different control speeds, reservoir's energies and temperatures\textemdash}As shown in Fig.~\ref{Fig4e}, the conversion efficiency of information-to-work shows a prominent dependence on the reservoir's temperature and control speed, while the reservoir's energy does not significantly promote the conversion efficiency. For the given control speed and reservoir's energy, the finite-size effect always restricts the optimal reservoir's temperature at a finite value, which is almost fixed at the value $T_{\rm opt}=0.3$ for different reservoir's energy while the optimal temperature moves towards zero as the decrease of speed. In the adiabatic limit, the Landauer's bound can be reached at the zero temperature, while cannot be saturated for the finite temperature.

\end{document}